\documentclass[11pt,a4paper]{article}

\usepackage[margin=1in]{geometry}
\usepackage[T1]{fontenc}
\usepackage[utf8]{inputenc}
\usepackage{microtype}
\usepackage{amsmath,amssymb,mathtools,bm}
\usepackage{graphicx}
\usepackage{booktabs}
\usepackage{array}
\usepackage{siunitx}
\usepackage{xcolor}
\usepackage[numbers,square,sort&compress]{natbib}
\usepackage[colorlinks=true,allcolors=blue]{hyperref}
\usepackage[font=small,labelfont=bf,labelsep=space]{caption}

\newenvironment{ruledtabular}{}{}

\newcommand{\Tr}{\operatorname{Tr}}
\newcommand{\id}{\mathbb I}
\newcommand{\D}{\mathcal D}

\newcommand{\eps}{\epsilon}

\newcommand{\ket}[1]{|#1\rangle}
\newcommand{\bra}[1]{\langle#1|}

\title{Front-Loaded Relaxation-Time Allocation for Quantum-State Preparation in a Finite-Memory Collision Model}

\author{Amin Mohammadi\\[4pt]
\normalsize Department of Physical Chemistry, School of Science, University of Tehran, Tehran, Iran\\
\normalsize amin.mohammadi@ch.sharif.edu\\
\normalsize ORCID: https://orcid.org/0009-0005-3793-1604}
\date{}

\begin{document}
\maketitle

\begin{abstract}
We analyze a fixed-budget timing problem in a four-qubit finite-memory collision
model of quantum cooling. The compression permutation and collision operations are
prescribed, while the target and two retained memories undergo finite-temperature
relaxation between cycles. At a finite-collision reference point, optimizing the
allocation of relaxation time over all candidate memory-selection sequences raises
the five-cycle target polarization from $0.901741$, obtained by distributing the same
budget uniformly over the same sequence, to $0.908467$---an absolute gain of
$6.73\times10^{-3}$. A two-interval front-loaded policy recovers $99.77\%$ of this
gain, and in the equal-memory-rate case the optimum collapses to a single
first-interval wait. All optima are computed with adjoint gradients validated against
finite differences to below $10^{-9}$. The result is a model-specific finite-horizon
effect, not a new heat-bath algorithmic cooling bound or an advantage over
partner-pairing algorithmic cooling.
\end{abstract}


\section{Introduction}

Reliable preparation of low-entropy qubit states is a basic
requirement for many quantum-information tasks. In practical
quantum processors, initialization quality affects the usefulness
of subsequent gates, measurements, and error-management routines.
Algorithmic cooling addresses this problem by combining entropy
compression among computational qubits with contact to reset
resources. Early proposals established scalable spin-cooling
strategies and their connection to reversible data compression,
while subsequent work developed the heat-bath algorithmic cooling
(HBAC) framework and analyzed its physical limits
\citep{SchulmanVazirani1999,Boykin2002,Fernandez2004,Schulman2005}.
The partner-pairing algorithm (PPA), achievable-polarization
bounds, and resource-theoretic approaches to purification provide
important reference points for finite-register cooling
\citep{RaeisiMosca2015,RodriguezBriones2016,TicozziViola2014}.
Together, these developments establish the theoretical foundations
of algorithmic cooling and highlight the importance of the
ancillary resources available to the target system.

Beyond their theoretical development, HBAC protocols have also
been investigated from an experimental and implementation-oriented
perspective. Experimental demonstrations include solid-state NMR
implementations of heat-bath cooling and multiple rounds of
algorithmic cooling, while liquid-state NMR work has explored
practical pulse-level realizations
\citep{Baugh2005,Ryan2008,Atia2016}. A closely related
hardware-oriented feasibility study analyzed HBAC with hyperfine
spin qubits in irradiated malonic acid as a quantum-information-
processing platform \citep{ParkQIP2015}. Practical algorithmic
variants, reviews of spin-based HBAC, and state-independent robust
protocols have also addressed the implementation challenge of population-
sorting operations across successive cooling iterations
\citep{Elias2011,ParkReview2016,RaeisiKieferovaMosca2019,Shende2024}.
These studies illustrate the continuing interest in translating
algorithmic cooling protocols into experimentally accessible
quantum-information platforms.

More recent developments have extended this interest to quantum
processors and other quantum-information applications. Qubit
purification has been demonstrated on a quantum processing unit,
and a minimal algorithmic refrigerator has been analyzed
experimentally and thermodynamically
\citep{Solfanelli2022,Soldati2022}. Dynamic cooling on contemporary
quantum computers provides further evidence of the relevance of
algorithmic cooling to current quantum-processing platforms
\citep{Bassman2024}. In 2026, HBAC-inspired cooling was applied to
quantum machine learning, while another study incorporated HBAC
into quantum Otto refrigeration
\citep{RodriguezPark2026,Wang2026}. These developments illustrate
the relevance of reliable qubit initialization across different
quantum-information and quantum-technology applications.

An important complementary direction concerns the role of
correlations and memory in quantum cooling. Correlations can
modify the achievable cooling performance, while composite
collision models provide a systematic framework for describing
repeated interactions and retained environmental degrees of
freedom \citep{CorrelationEnhanced2017,Lorenzo2017,Ciccarello2022}.
In particular, Taranto \emph{et al.} established a finite-memory
collision framework for quantum cooling and developed protocols
that exploit previously interacting carriers as memory resources
\citep{Taranto2020}. Related studies have examined thermalization
with finite molecular complexity, cooling with a finite collection
of thermal qubits, and finite-resource control trade-offs
\citep{HuScarani2025,Xuereb2025,ThermodynamicGeometry2025}.
More broadly, the thermodynamic consequences of general quantum
processes have also been investigated in connection with
extractable work and the quantum properties of open-system
dynamics \citep{MohammadiShafiee2024}. Together, these works
highlight the importance of accounting for correlations, memory
resources, and the physical constraints of the cooling process.

Motivated by these developments, we investigate a specific
memory-retaining collision architecture in which a selected
memory qubit interacts directly with a fresh thermal ancilla
through a partial-SWAP, followed by a SWAP between the ancilla
and a retained reset register. The retained system consists of
a target qubit $T$, two memory qubits $M_1$ and $M_2$, and a
reset register $R$. At cycle $n$, a fixed compression permutation
acts on $T M_{j_n} R$, where $j_n\in\{1,2\}$ selects the memory.
The selected memory then interacts with a fresh ancilla $A_n$
through the partial-SWAP, after which $R$ and $A_n$ are swapped
and the outgoing ancilla is traced out. During the inter-cycle
waiting intervals, $T$, $M_1$, and $M_2$ relax toward a common
thermal reference, while $R$ remains isolated. Thus, the reset
register is not independently rethermalized after each cycle;
it can retain correlations with the memory carriers.

This architecture differs from standard PPA, in which the
compression permutation is selected by sorting the current
computational-basis populations at every iteration, followed
by thermal reinitialization of the reset register. It is also
distinct from the unrestricted step-wise spectral protocol of
Taranto \emph{et al.} \citep{Taranto2020}, which permits
state-dependent rearrangements over larger joint registers.
We use PPA and the Taranto-inspired construction as calibration
benchmarks under their respective stronger control assumptions,
rather than as equal-hardware implementations. In contrast,
the compression permutation and partial-SWAP strength in the
present model are prescribed. The control variable investigated
here is the allocation of a fixed total waiting-time budget
among the inter-cycle relaxation intervals.

The central question is how to distribute a fixed total waiting-time budget among the inter-cycle relaxation intervals. This allocation involves competing effects: relaxation can partially restore a memory depleted by a preceding collision and modify its correlations with the reset register, thereby reshaping the populations available to a subsequent compression operation. At the same time, relaxation drives a target that has already been cooled toward the thermal equilibrium state, partially undoing the accumulated polarization. We address this question through a
finite-horizon optimization of the memory-selection sequence
and the inter-cycle waiting times. At the finite-collision
reference point, the optimized waiting schedule improves the
terminal target polarization relative to uniform waiting,
although a simple two-interval front-loaded policy captures
almost all of this gain. When the two memory relaxation rates
are equal, the optimal allocation reduces to a single
first-interval wait. The adjoint calculation provides a
sensitivity and optimality diagnostic for this constrained
problem, rather than a new general control principle. The
result is a model-specific timing effect: it establishes
neither a new HBAC bound, a general advantage over PPA, nor
a thermodynamic-efficiency improvement.

\section{Finite-memory collision model}
\label{sec:model}

\subsection{Registers and initial resources}

The retained register is ordered as
\begin{equation}
(T,M_1,M_2,R),
\end{equation}
and a fresh qubit $A_n$ is appended during cycle $n$. All qubits have the same energy gap $\Delta>0$ and Hamiltonian
\begin{equation}
H_X=\Delta\ket{1}_X\bra{1},\qquad X\in\{T,M_1,M_2,R,A_n\}.
\label{eq:singleH}
\end{equation}
The incoming ancilla is diagonal in the energy basis,
\begin{equation}
\tau(q_A)=q_A\ket{0}\bra{0}+(1-q_A)\ket{1}\bra{1},
\label{eq:tau}
\end{equation}
with polarization and purity
\begin{equation}
\eps_A=2q_A-1,\qquad \mathcal P_A=q_A^2+(1-q_A)^2.
\label{eq:ancilla}
\end{equation}
For the baseline numerical studies, $q_A=0.85$, so $\eps_A=0.70$ and $\mathcal P_A=0.745$. The state $\tau(q_A)$ is the common Gibbs reference for the target and memory registers. Thus, the fresh ancilla is a thermal, finite-purity qubit relative to the chosen Hamiltonian and temperature; it is not an additional pure-state resource.

The initial retained state is
\begin{equation}
\rho_0=\frac{\id_T}{2}\otimes\tau_{M_1}(q_A)\otimes\tau_{M_2}(q_A)\otimes\tau_R(q_A).
\label{eq:initial}
\end{equation}
Neither memory carries excess initial nonequilibrium free energy relative to the chosen Gibbs reference. A fresh ancilla in the same state is supplied in every cycle.

\subsection{Fixed selected-memory compression}

At cycle $n$, a discrete control $j_n\in\{1,2\}$ selects memory $M_{j_n}$. On the three-qubit basis $\ket{T M_{j_n}R}$, the compression unitary $U_c$ is the fixed permutation
\begin{equation}
\begin{aligned}
\ket{001}&\leftrightarrow\ket{010},\\
\ket{011}&\leftrightarrow\ket{100},\\
\ket{101}&\leftrightarrow\ket{110},
\end{aligned}
\label{eq:fixedperm}
\end{equation}
with all other computational-basis states unchanged. The corresponding unitary on the retained register is $U_j=U_c^{(TM_jR)}\otimes\id_{M_{\bar j}}$.

Equation~\eqref{eq:fixedperm} defines a fixed compression permutation, not an online population-sorting PPA. In particular, it does not re-sort the current joint population vector at each iteration. Online PPA and related spectral-sorting procedures are treated separately as benchmarks in Sec.~\ref{sec:benchmarks}.

\subsection{Finite-purity collision and reset}

Following compression, the selected memory interacts with the fresh ancilla through
\begin{equation}
\begin{aligned}
V_{M_jA}(\theta)&=e^{-i\theta S_{M_jA}}\\
&=\cos\theta\,\id-i\sin\theta\,S_{M_jA},\qquad y=\sin^2\theta,
\end{aligned}
\label{eq:partialSWAP}
\end{equation}
where $S_{M_jA}$ is the two-qubit SWAP operator. Subsequently, $R$ and $A$ are exchanged by $S_{RA}$. For equal energy gaps, both partial-SWAP and SWAP commute with their corresponding bare two-qubit Hamiltonians.

The complete cycle channel on the retained state is
\begin{align}
\mathcal C_j(\rho)={}&\Tr_A\Bigl\{S_{RA}V_{M_jA}
\bigl[U_j\rho U_j^\dagger\otimes\tau_A(q_A)\bigr]
\nonumber\\[-1mm]
&\hspace{17mm}\times V_{M_jA}^\dagger S_{RA}^\dagger\Bigr\}.
\label{eq:cyclemap}
\end{align}
The map is completely positive and trace preserving because it is obtained from a unitary on the enlarged register followed by a partial trace. Its Kraus operators follow by resolving the incoming ancilla and the traced outgoing ancilla in an orthonormal basis.

The outgoing ancilla can be correlated with the retained system before it is traced out. Consequently, the reset register after a cycle need not equal $\tau(q_A)$ and need not be uncorrelated with the memory carriers. This differs from ideal thermal replacement in standard HBAC. The complete $16\times16$ density matrix of $TM_1M_2R$ is retained between cycles.

\subsection{Finite-temperature relaxation including target \texorpdfstring{$T_1$}{T1}}

During an inter-cycle waiting interval, the target and both memory qubits relax toward $\tau(q_A)$ with rates $\gamma_T,\gamma_1,\gamma_2$, respectively. The reset register $R$ is not coupled to the waiting bath; it remains part of the retained, potentially correlated collision register. Define
\begin{equation}
\sigma_-^{(X)}=\ket{0}_X\bra{1},\qquad \sigma_+^{(X)}=\ket{1}_X\bra{0}.
\end{equation}
The waiting generator is
\begin{align}
\mathcal L(\rho)=\sum_{X\in\{T,M_1,M_2\}}\gamma_X\bigl[&q_A\D[\sigma_-^{(X)}](\rho)
\nonumber\\
&+(1-q_A)\D[\sigma_+^{(X)}](\rho)\bigr],
\label{eq:Lindblad}
\end{align}
where $\gamma_{M_j}=\gamma_j$ and $\D[L](\rho)=L\rho L^\dagger-\tfrac12\{L^\dagger L,\rho\}$. The waiting channel is
\begin{equation}
\mathcal G_\tau=e^{\tau\mathcal L}.
\label{eq:wait}
\end{equation}
For an isolated qubit $X\in\{T,M_1,M_2\}$, its excited-state population obeys
\begin{equation}
p_1(\tau)=e^{-\gamma_X\tau}p_1(0)+(1-e^{-\gamma_X\tau})(1-q_A),
\label{eq:poprelax}
\end{equation}
and its energy-basis coherence decays as $e^{-\gamma_X\tau/2}$. The waiting map acts on the complete retained density matrix, so correlations involving the target and memories are allowed to evolve.

\section{Finite-horizon control and adjoint sensitivity}
\label{sec:control}

\subsection{Forward channel sequence and finite-horizon objective}

A protocol with $N$ cooling cycles is specified by a discrete
memory-selection sequence
$\bm j=(j_1,\ldots,j_N)$, with $j_n\in\{1,2\}$, and by the
$N-1$ waiting times
$\bm\tau=(\tau_1,\ldots,\tau_{N-1})$. The initial retained state
is denoted by $\rho_0$. We write $\mathcal C_j$ for the complete
cycle channel when memory $M_j$ is selected. This channel includes
the prescribed compression permutation, the interaction with the
fresh ancilla, the reset SWAP, and the trace over the outgoing
ancilla. Thus, $\mathcal C_j$ is a completely positive,
trace-preserving (CPTP) map acting on the four-qubit retained
register. The waiting channel is the Lindblad semigroup
$\mathcal G_\tau=\exp(\tau\mathcal L)$, where $\mathcal L$ acts on
$T,M_1,M_2$ and leaves $R$ isolated.

To keep the timing convention explicit, let $\bar\rho_n$ denote
the retained state immediately after cycle $n$ and before the
following wait, and let $\rho_n$ denote the state immediately
after that wait. The forward recursion is
\begin{equation}
\bar\rho_n=\mathcal C_{j_n}(\rho_{n-1}),\qquad
\rho_n=\mathcal G_{\tau_n}(\bar\rho_n),\quad n=1,\ldots,N-1.
\label{eq:forward}
\end{equation}
No waiting interval is included after the terminal cycle, so that
\begin{equation}
\bar\rho_N=\mathcal C_{j_N}(\rho_{N-1}).
\end{equation}
The objective is the target polarization after this final cycle,
\begin{equation}
J(\bm j,\bm\tau)=\eps_T^{(N)}
=\Tr(Z_T\bar\rho_N),
\label{eq:objective}
\end{equation}
where
$Z_T=(\ket 0\bra 0-\ket 1\bra 1)_T\otimes\id_{M_1M_2R}$.
The observable is written on the full retained Hilbert space, even
though it measures only the target qubit; the collision maps can
couple the target to the selected memory and reset register.

For a fixed discrete sequence $\bm j$ and a fixed total waiting-time
budget $B$, the continuous part of the optimization problem is
\begin{equation}
\max_{\bm\tau}J(\bm j,\bm\tau),\qquad
\tau_k\geq0,\qquad
\sum_{k=1}^{N-1}\tau_k=B.
\label{eq:opt}
\end{equation}
The discrete sequence is treated separately by enumerating the
candidate memory-selection strings and solving Eq.~\eqref{eq:opt}
for each string. The adjoint calculation below supplies the gradient
of the continuous objective for a fixed string.

\subsection{Heisenberg-picture adjoint and sensitivity gradient}

The forward calculation propagates density operators. The adjoint
calculation propagates observables in the opposite direction. For a
linear quantum map $\mathcal E$, its Heisenberg-picture dual
$\mathcal E^\dagger$ is defined by the trace-duality relation
\begin{equation}
\Tr\!\left[A\,\mathcal E(\rho)\right]
=\Tr\!\left[\mathcal E^\dagger(A)\,\rho\right]
\label{eq:trace_duality}
\end{equation}
for every input state $\rho$ and observable $A$. For example, if
$\mathcal E(\rho)=\sum_\alpha K_\alpha\rho K_\alpha^\dagger$ is
written in Kraus form, then
$\mathcal E^\dagger(A)=\sum_\alpha K_\alpha^\dagger A K_\alpha$.
The dual of a trace-preserving map is unital. These relations are
standard properties of quantum channels; see, for example,
Ref.~\citep{Watrous2018}. In the present problem,
$\mathcal C_j^\dagger$ is the dual of the complete cycle channel,
not merely the unitary adjoint of the compression permutation, and
$\mathcal G_\tau^\dagger=\exp(\tau\mathcal L^\dagger)$ is the dual
of the thermal-relaxation semigroup.

The final target-polarization observable is first propagated
backward through the last cycle. We therefore define the terminal
adjoint observable as
\begin{equation}
O_{N-1}=\mathcal C_{j_N}^\dagger(Z_T).
\label{eq:Oterminal}
\end{equation}
Propagating this observable through the preceding waiting and cycle
maps gives the backward recursion
\begin{equation}
O_k=\mathcal C_{j_{k+1}}^\dagger
\!\left[\mathcal G_{\tau_{k+1}}^\dagger(O_{k+1})\right],
\quad k=N-2,\ldots,1.
\label{eq:Orecursion}
\end{equation}
Repeated use of Eq.~\eqref{eq:trace_duality} then gives
\begin{equation}
J=\Tr(Z_T\bar\rho_N)
=\Tr(O_{N-1}\rho_{N-1})
=\Tr(O_k\rho_k),
\qquad k=1,\ldots,N-1.
\label{eq:adjoint_objective}
\end{equation}
Thus, $O_k$ is an effective observable at the end of waiting interval
$k$: it contains the effect of every subsequent collision and
relaxation operation on the final target measurement. Although
$Z_T$ acts only on $T$, the backward-propagated $O_k$ generally acts
on all four retained qubits because later cycle channels couple the
registers.

We now differentiate the objective with respect to one waiting time
$\tau_k$, holding the other waiting times and the discrete sequence
fixed. Since
\begin{equation}
\rho_k=\mathcal G_{\tau_k}(\bar\rho_k)
=e^{\tau_k\mathcal L}(\bar\rho_k),
\end{equation}
and $\bar\rho_k$ is independent of $\tau_k$, the derivative of the
semigroup is
\begin{equation}
\frac{\partial\rho_k}{\partial\tau_k}
=\mathcal L e^{\tau_k\mathcal L}(\bar\rho_k)
=\mathcal L(\rho_k).
\label{eq:state_time_derivative}
\end{equation}
Using Eq.~\eqref{eq:adjoint_objective}, and noting that $O_k$ depends
only on the operations after interval $k$, we obtain
\begin{align}
g_k\equiv\frac{\partial J}{\partial\tau_k}
&=\Tr\!\left[
O_k\frac{\partial\rho_k}{\partial\tau_k}
\right]\\
&=\Tr\!\left[O_k\mathcal L(\rho_k)\right].
\label{eq:gradient}
\end{align}
Equivalently, by trace duality for the generator,
$g_k=\Tr[\mathcal L^\dagger(O_k)\rho_k]$.
The gradient therefore combines two pieces of information:
$\mathcal L(\rho_k)$ is the instantaneous state change generated by
waiting, while $O_k$ weights that change by its effect on the final
polarization. In particular, $g_k$ is not merely the instantaneous
rate of change of the target polarization during interval $k$; it
also includes the influence of memory recovery and memory--reset
correlations on all subsequent compression cycles.

This forward-state/backward-observable construction is a standard
form of adjoint sensitivity analysis. Adjoint methods are widely
used when a terminal objective depends on a state generated by a
sequence of dynamical maps, since one backward propagation yields
sensitivities with respect to multiple control parameters
\citep{GilesPierce2000}. Related gradient-based methods are also
established in quantum control, including optimization of spin
trajectories and pulse sequences
\citep{Khaneja2005}. Here the same general principle is applied to
the waiting times in a finite sequence of CPTP collision and
relaxation maps; no new general optimal-control theorem is claimed.

\subsection{KKT conditions and marginal waiting-time allocation}

The fixed-budget constraint couples the waiting intervals: increasing
one interval requires decreasing at least one other interval. To
interpret the optimum, consider the Lagrangian for the maximization
problem in Eq.~\eqref{eq:opt},
\begin{equation}
\mathcal{L}_{\mathrm{KKT}}(\bm\tau,\lambda,\bm\mu)
=J(\bm j,\bm\tau)
-\lambda\!\left(\sum_{k=1}^{N-1}\tau_k-B\right)
+\sum_{k=1}^{N-1}\mu_k\tau_k,
\label{eq:lagrangian}
\end{equation}
where $\mu_k\geq0$ are the multipliers associated with the
inequality constraints $\tau_k\geq0$. The Karush--Kuhn--Tucker
(KKT) conditions combine stationarity, primal feasibility, dual
feasibility, and complementary slackness
\citep{NocedalWright2006}:
\begin{align}
g_k-\lambda+\mu_k&=0,\label{eq:kkt_stationarity}\\
\tau_k&\geq0,\qquad \sum_{k=1}^{N-1}\tau_k=B,\label{eq:kkt_primal}\\
\mu_k&\geq0,\qquad \mu_k\tau_k=0.
\label{eq:kkt_complementarity}
\end{align}
If an interval is active, $\tau_k>0$, complementary slackness gives
$\mu_k=0$, and stationarity requires $g_k=\lambda$. If an interval
is inactive, $\tau_k=0$, its multiplier can be positive, and
stationarity gives $g_k=\lambda-\mu_k\leq\lambda$. Hence,
\begin{equation}
\boxed{
 g_k=\lambda\quad(\tau_k>0),\qquad
 g_k\leq\lambda\quad(\tau_k=0).
}
\label{eq:kkt}
\end{equation}

The same result can be understood directly by transferring a small
amount of waiting time between two intervals. If $\tau_k>0$ and
$\tau_\ell>0$, the feasible perturbation
$\delta\tau_k=\delta$ and $\delta\tau_\ell=-\delta$ changes the
objective to first order by
\begin{equation}
\delta J=(g_k-g_\ell)\,\delta+o(\delta).
\end{equation}
At a local maximum, neither transfer direction can increase $J$;
therefore all active intervals must have equal marginal benefit.
If $\tau_k=0$, only a transfer that increases this interval is
feasible, so its marginal benefit cannot exceed the common value
$\lambda$ of the active intervals. In this sense, $\lambda$ is the
marginal value, or shadow price, of the fixed waiting-time budget.

The KKT relations are first-order necessary conditions for a local
optimum under the usual constraint-qualification assumptions. They
do not by themselves establish a global maximum: the objective is
not assumed to be concave in the waiting times. For this reason, the
numerical analysis uses multiple initial allocations and reports
feasibility, gradient-validation, and KKT-residual checks separately.

\subsection{Numerical optimizer and implementation checks}
All constrained waiting-time optimizations reported here use SciPy's sequential least-squares programming (SLSQP) solver, which is based on sequential quadratic programming for problems with equality constraints and bounds \citep{Kraft1988,Virtanen2020}. The decision vector is constrained directly by the box bounds $0\leq\tau_k\leq B$ and the equality constraint $\sum_k\tau_k=B$. No projected-gradient iteration, manual simplex projection, or custom backtracking line search is used in the reported calculations; the solver handles the constrained step internally. Unless otherwise stated, the objective is the negative terminal target polarization, and the analytic adjoint gradient is supplied for the fixed-permutation collision model. For the fixed-permutation five-cycle sequence search, only finite SLSQP outputs satisfying $|\sum_k\tau_k-B|\leq10^{-7}$ and $-10^{-8}\leq\tau_k\leq B+10^{-8}$ are retained; the highest terminal-polarization feasible result is selected.

For the five-cycle discrete search, all $2^5=32$ memory-selection sequences are considered. For each sequence, the full density-matrix objective is optimized from seven initial allocations: the uniform point, the four simplex vertices, and two Dirichlet-distributed points with concentration vector $(1,1,1,1)$. Sequences are traversed in lexicographic order, and the zero-based sequence index is added to the base pseudo-random seed $20261214$; the optimizer then adds the sequence offset $\sum_{k=1}^{5} k j_k$ when initializing its Dirichlet generator. SLSQP uses \texttt{maxiter=160} and \texttt{ftol=1e-12}, with a retained-result budget residual tolerance of $10^{-7}$. The selected baseline sequence $(2,2,2,2,1)$ is independently rechecked from 21 starts: the uniform point, all four vertices, and 16 additional Dirichlet points generated with seed $20261214$, using \texttt{maxiter=350} and \texttt{ftol=1e-13}. The reported baseline point is the best feasible result from this independent refinement.

For $N=8,10,12$, all $2^N$ memory sequences are ranked under uniform waiting using the exact population-vector update. Only the five highest-ranked candidates at each horizon are subsequently refined with the full density-matrix dynamics. Each candidate uses the same five deterministic initial allocations: (i) uniform waiting; (ii) all budget in the first interval; and (iii)--(v) two-slot allocations with first/second shares $(0.75,0.25)$, $(0.50,0.50)$, and $(0.25,0.75)$, with all remaining components zero. These runs use SLSQP with the same box and budget constraints, \texttt{maxiter=100}, and \texttt{ftol=1e-11}. All 15 reported top-five refinements terminated successfully and satisfied the budget constraint to the recorded tolerance. This remains a restricted candidate search: neither the five initial points nor the top-five candidate selection certifies a continuous or mixed discrete--continuous global optimum, and sequences outside the top five are not refined.

The adjoint directional derivatives were independently checked against finite differences at an interior waiting vector, a boundary vector, and the reported optimum. The perturbations were tangent to the fixed-budget simplex; central differences were used within the active face and a one-sided difference was used to open an inactive interval. The step was $h=10^{-6}$. The largest absolute discrepancy was below $4.6\times10^{-10}$ at all three points (Table~\ref{tab:gradientvalidation}). The implemented fixed permutations and Kraus maps were also checked numerically: the maximum Kraus-completeness residual was $8.9\times10^{-16}$, and for 20 random input states (10 pure states and 10 full-rank states) the maximum trace error was $4.5\times10^{-16}$ and the minimum output eigenvalue was $-1.1\times10^{-16}$, consistent with positivity up to floating-point roundoff (Table~\ref{tab:channelvalidation}). Complete positivity follows analytically from the Kraus constructions; these numerical tests are implementation checks rather than a replacement for that argument. 

At the independently refined reported optimum, the active gradients are $g_1=3.78541162\times10^{-4}$, $g_2=3.78541112\times10^{-4}$, and $g_3=3.78541488\times10^{-4}$, each within $2.34\times10^{-10}$ of the common multiplier $\lambda=3.78541254\times10^{-4}$. The inactive fourth interval has $g_4=-5.43650857\times10^{-3}<\lambda$. Thus, the reported point satisfies both the active-face equality and inactive-slot inequality in the KKT conditions to numerical precision; it is not identified solely by the SLSQP termination flag.

\begin{table}[t]
\caption{Adjoint-gradient validation for the five-cycle baseline sequence $(2,2,2,2,1)$ at $q_A=0.85$, $y=0.4$, $(\gamma_T,\gamma_1,\gamma_2)=(0.13,0.20,0.65)$, and $B=4$. Directional derivatives are taken along feasible tangent directions of the fixed-budget simplex. The boundary and optimum checks include a forward difference that opens the inactive fourth interval.}
\label{tab:gradientvalidation}
\begin{ruledtabular}
\begin{tabular}{l c c}
Test point & Waiting vector & Maximum absolute discrepancy \\
\hline
Interior & $(0.8,1.1,0.9,1.2)$ & $8.6\times10^{-11}$ \\
Boundary & $(2.0,1.5,0.5,0)$ & $4.6\times10^{-10}$ \\
Reported optimum & $(3.137220,0.724342,0.138438,0)$ & $4.1\times10^{-10}$ \\
\end{tabular}
\end{ruledtabular}
\end{table}

\begin{table}[t]
\caption{Numerical checks of the implemented channels at $q_A=0.85$, $y=0.4$, and $(\gamma_T,\gamma_1,\gamma_2)=(0.13,0.20,0.65)$, with $B=4$. Waiting-map completeness is checked at $\tau=0$, $0.724342$, $3.137220$, and $4$. Kraus-completeness residuals are Frobenius norms; state checks use 20 random pure or full-rank density matrices propagated through a cycle and a waiting map.}
\label{tab:channelvalidation}
\begin{ruledtabular}
\begin{tabular}{l c}
Check & Value \\
\hline
Maximum fixed-permutation unitarity residual & $0$ \\
Maximum cycle-map Kraus-completeness residual & $8.9\times10^{-16}$ \\
Maximum local generalized-amplitude-damping completeness residual & $2.3\times10^{-16}$ \\
Maximum trace-preservation error on test states & $4.5\times10^{-16}$ \\
Minimum output eigenvalue on test states & $-1.1\times10^{-16}$ \\
\end{tabular}
\end{ruledtabular}
\end{table}

\section{Physical mechanism and numerical results}
\label{sec:results}

\subsection{Baseline parameters and optimized schedule}

Unless stated otherwise, the baseline parameters are
\begin{equation}
\begin{gathered}
q_A=0.85,\qquad y=0.40,\qquad (\gamma_1,\gamma_2)=(0.20,0.65),\\
\gamma_T=0.13,\qquad N=5,\qquad B=4.
\end{gathered}
\label{eq:baseline}
\end{equation}
The rates are expressed in inverse units of the reference time used for the waiting intervals. Thus, $T_{1,M_1}=5$, $T_{1,M_2}\simeq1.538$, and $T_{1,T}\simeq7.692$ in these units. The collision strength $y=0.4$ is an intermediate, nonzero partial-SWAP setting chosen to retain a memory--ancilla interaction; it is not selected to maximize polarization.

For the five-cycle baseline, all $2^5=32$ memory-selection sequences are enumerated and the continuous waiting-time problem is optimized for each sequence using the adjoint gradient and multistart SLSQP. The best sequence is
\begin{equation}
\bm j^*=(2,2,2,2,1),
\end{equation}
and the optimized waiting schedule is
\begin{equation}
\boxed{\bm\tau^*=(3.137220,\ 0.724342,\ 0.138438,\ 0).}
\label{eq:baselinewait}
\end{equation}
It yields
\begin{equation}
\eps_{T,\mathrm{opt}}^{(5)}=0.90846700,
\end{equation}
compared with $0.90174106$ for uniform waiting $(1,1,1,1)$ with the same sequence and total waiting time. The improvement is $6.73\times10^{-3}$, or about $0.67$ percentage points of polarization. It is a finite-time gain within the specified collision architecture; it does not approach or exceed the standard PPA benchmarks discussed in Sec.~\ref{sec:benchmarks}.

\subsection{A front-loaded policy captures nearly all of the timing gain}

The optimized schedule is strongly front-loaded, so we compare it with a restricted one-parameter policy rather than treating the four-variable optimizer as indispensable. With the sequence fixed at $(2,2,2,2,1)$, the full schedule gives $\eps_T=0.90846700$. Restricting the waits to $(t,B-t,0,0)$ and optimizing only $t$ gives $t=3.272370$ and $\eps_T=0.90845179$. This simple two-slot policy recovers $99.77\%$ of the full improvement over uniform waiting. The even simpler endpoint choice $(B,0,0,0)$ gives $\eps_T=0.90817371$, or $95.64\%$ of the full improvement.

\begin{table}[t]
\caption{Waiting policies for the baseline sequence and $B=4$}
\label{tab:frontload}
\begin{ruledtabular}
\resizebox{\textwidth}{!}{\begin{tabular}{l c c}
Policy & Waiting vector & $\eps_T$ \\
\hline
Uniform & $(1,1,1,1)$ & $0.901741$ \\
Full optimum & $(3.137220,0.724342,0.138438,0)$ & $0.908467$ \\
Two-slot & $(3.272370,0.727630,0,0)$ & $0.908452$ \\
First-slot only & $(4,0,0,0)$ & $0.908174$ \\
\end{tabular}}
\end{ruledtabular}
\end{table}

The two-slot policy is only $1.52\times10^{-5}$ below the full optimum. Thus, for this baseline the adjoint analysis verifies and refines a simple front-loading rule; the numerical evidence does not support presenting the full unequal schedule as a qualitatively more powerful control strategy.

\subsection{Physical origin: memory rethermalization, correlation relaxation, and target relaxation}

The optimized sequence selects the faster-relaxing memory $M_2$ for the first four cycles and leaves $M_1$ for the final compression. To define the diagnostics used below, let $\varrho$ denote the four-qubit retained state at the snapshot under consideration and let
\begin{equation}
\varrho_{M_2R}=\Tr_{TM_1}\varrho
\label{eq:m2r-reduced}
\end{equation}
be its reduced state on the selected memory and reset register. The quantum mutual information is
\begin{equation}
I_Q(M_2:R)_{\varrho}
=S(\varrho_{M_2})+S(\varrho_R)-S(\varrho_{M_2R}),\qquad
S(\sigma)=-\Tr(\sigma\log_2\sigma),
\label{eq:qmi-m2r}
\end{equation}
where $S$ is the von Neumann entropy. This quantity measures the total correlations between $M_2$ and $R$, including both classical and quantum correlations; it is not an entanglement measure. It is expressed in bits \citep{Watrous2018}.

For comparison, define the computational-basis joint probabilities and their marginals by
\begin{equation}
p_{mr}=\langle mr|\varrho_{M_2R}|mr\rangle,\qquad
p_m=\sum_{r=0}^1p_{mr},\qquad p_r=\sum_{m=0}^1p_{mr}.
\end{equation}
The Shannon mutual information of these populations is
\begin{equation}
I_{\mathrm{comp}}(M_2:R)_{\varrho}
=\sum_{m,r=0}^1p_{mr}\log_2\!\left(\frac{p_{mr}}{p_mp_r}\right),
\label{eq:classical-mi-m2r}
\end{equation}
with zero-probability terms taken to be zero. It is the classical mutual information between the outcomes of local computational-basis measurements on $M_2$ and $R$ \citep{CoverThomas2006}. It therefore captures only the classical correlations visible in those populations, rather than all the correlations in the density operator, and cannot exceed the quantum mutual information in Eq.~\eqref{eq:qmi-m2r}.

We also quantify the off-diagonal part of the joint state through the Frobenius norm
\begin{equation}
\mathcal C_F(\varrho_{M_2R})
=\left\|\varrho_{M_2R}-\Delta_{M_2R}(\varrho_{M_2R})\right\|_F,
\qquad
\|X\|_F=\sqrt{\Tr(X^\dagger X)},
\label{eq:cf-m2r}
\end{equation}
where complete dephasing in the product computational basis is
\begin{equation}
\Delta_{M_2R}(\varrho_{M_2R})
=\sum_{m,r=0}^1|mr\rangle\langle mr|\varrho_{M_2R}|mr\rangle\langle mr|.
\end{equation}
Unlike the two mutual informations, $\mathcal C_F$ is dimensionless and is not measured in bits. It is a basis-dependent measure of the total magnitude of the off-diagonal matrix elements of $\varrho_{M_2R}$ \citep{Baumgratz2014}. Since it includes all such elements, it does not distinguish local coherence within either register from off-diagonal structure associated with their joint state, and it is not an entanglement measure.

The state immediately after the first complete compression/collision/reset step is $\bar\rho_1$, while the state after the first waiting interval is $\rho_1=\mathcal G_{\tau_1}(\bar\rho_1)$ [Eq.~\eqref{eq:forward}]. For $\varrho=\bar\rho_1$, we obtain $I_Q(M_2:R)=0.201564$ bits, $I_{\mathrm{comp}}(M_2:R)=0.013577$ bits, and $\mathcal C_F(\varrho_{M_2R})=0.242487$. After the first wait, for $\varrho=\rho_1$, these values decrease to $0.031626$ bits, $0.000356$ bits, and $0.087475$, respectively. The different magnitudes are expected because the two mutual informations quantify different kinds of correlation, whereas the Frobenius norm measures off-diagonal matrix elements rather than correlations or entropy.

The target polarization remains $0.70$ after the first compression/collision/reset step, whereas the local marginal polarization of $M_2$ is $0.28$, below its bath value $0.70$. Here the polarization of a qubit $X$ is $\epsilon_X=\Tr[(|0\rangle\langle0|-|1\rangle\langle1|)\varrho_X]$, with $\varrho_X$ its reduced state; the common bath polarization is $\epsilon_A=2q_A-1=0.70$. The long first wait, $\tau_1\simeq3.137$, thermally restores the $M_2$ marginal toward its bath value: its polarization rises to $0.645344$, while the target remains at $0.70$. Thus, the first interval jointly rethermalizes the depleted $M_2$ marginal and reduces the total $M_2$--$R$ correlations and the off-diagonal part of their joint state, without yet depolarizing the target. These changes occur together under the same local relaxation channel; the calculations do not identify a separate causal contribution from correlation attenuation while holding the marginal state fixed.

The wait also reshapes the joint populations entering the next compression. Because cycle 2 selects $M_2$, we consider the marginal $\varrho_{TM_2R}=\Tr_{M_1}\varrho$ in the ordered basis $|T M_2 R\rangle$ and define
\begin{equation}
p_{tmr}(\varrho)=\langle tmr|\varrho_{TM_2R}|tmr\rangle.
\label{eq:compression-populations}
\end{equation}
Thus, $p_{011}$ and $p_{100}$ are the probabilities of $|0_T1_{M_2}1_R\rangle$ and $|1_T0_{M_2}0_R\rangle$, respectively, after tracing out the unselected memory $M_1$. Immediately after cycle 1, using $\varrho=\bar\rho_1$, these populations are equal, $p_{011}=p_{100}=0.063750$. After the first wait, using $\varrho=\rho_1$ immediately before cycle 2, they become $p_{011}=0.040459$ and $p_{100}=0.087041$. Applying the $M_2$ relaxation alone produces this population shift; applying the same interval to $T$ or $M_1$ alone leaves the pair equal to $0.063750$ to the shown precision. The resulting positive imbalance $p_{100}-p_{011}$ means that the exchange $|011\rangle\leftrightarrow|100\rangle$ transfers more population into the target-ground subspace, increasing the target polarization during the next compression. The first wait therefore changes the input to the next compression through a combined relaxation-induced reshaping of the retained state: the $M_2$ marginal moves toward its thermal value while the $M_2$--$R$ correlations are attenuated, and the target remains at its bath polarization. Because these changes occur together under the same local $M_2$ channel, the present calculations do not isolate an independent causal contribution from correlation attenuation while holding the marginal fixed (or vice versa). The single-site isolation test identifies $M_2$ relaxation as the channel that generates the population imbalance; it does not decompose that imbalance into separate marginal and correlation contributions.

After the second and third compression steps, the target polarization rises above $0.70$. Its finite $T_1$ then makes waiting increasingly detrimental, although further relaxation of correlations involving $M_2$ can still provide a positive contribution to the next compression. The optimal intervals consequently shrink to $0.724$ and $0.138$. The fourth interval is zero because the final compression selects $M_1$, which has remained close to its initial Gibbs state; $M_2$ is no longer used, and additional waiting would mainly depolarize the target.

The target polarization after the successive compression/collision steps for the optimized schedule is $0.700000$, $0.793163$, $0.826404$, $0.863997$, and $0.908467$. For uniform waiting, the corresponding values are $0.700000$, $0.751189$, $0.829728$, $0.868035$, and $0.901741$. The optimized trajectory can lie below the uniform trajectory at intermediate cycles and still end above it; the control objective is terminal polarization, not monotonic dominance at every intermediate step.

The only compression swap in Eq.~\eqref{eq:fixedperm} that changes the target bit is $\ket{011}\leftrightarrow\ket{100}$. Immediately before this swap, $p_{100}>p_{011}$ in the baseline trajectory, so the exchange moves the larger population into the target-ground subspace. The corresponding total correlation, reported as the quantum mutual information $I_Q(M_2:R)$ defined in Eq.~\eqref{eq:qmi-m2r}, decreases over the optimized schedule, from $0.2016$ bits after cycle 1 to $0.0080$ bits after cycle 4. It should be distinguished from the computational-basis Shannon mutual information $I_{\mathrm{comp}}$ in Eq.~\eqref{eq:classical-mi-m2r}. Table~\ref{tab:cyclemechanism} lists the relevant populations and quantum mutual informations.

\begin{table}[t]
\caption{Cycle-resolved diagnostics for the optimized baseline sequence $(2,2,2,2,1)$. The populations $p_{011}$ and $p_{100}$ are evaluated immediately before the selected three-qubit compression, summing over the unselected memory. $I_Q(M_2:R)$ is evaluated after the collision/reset step and before the following wait}
\label{tab:cyclemechanism}
\begin{ruledtabular}
\begin{tabular}{c c c c c c}
Cycle $n$ & Selected memory & $\eps_{T,\mathrm{in}}$ & $p_{011}$ & $p_{100}$ & $I_Q(M_2:R)$ (bits)\\
\hline
1 & $M_2$ & 0.000000 & 0.011250 & 0.361250 & 0.201564\\
2 & $M_2$ & 0.700000 & 0.040459 & 0.087041 & 0.066860\\
3 & $M_2$ & 0.784790 & 0.038508 & 0.059315 & 0.020050\\
4 & $M_2$ & 0.824150 & 0.032062 & 0.051986 & 0.007982\\
5 & $M_1$ & 0.863997 & 0.023933 & 0.046168 & 0.001259\\
\end{tabular}
\end{ruledtabular}
\end{table}

\subsection{Coherences generated by the collision and their role in polarization}
The partial-SWAP is a coherent unitary and generates off-diagonal terms between the selected memory and the fresh ancilla whenever their input populations differ. The subsequent SWAP transfers these terms to correlations between the selected memory and the retained reset register $R$. For example, along the optimized baseline trajectory, the Frobenius norm of the off-diagonal part of the reduced state $\rho_{M_2R}$, Eq. ~\eqref{eq:cf-m2r},
is $0.2425$ immediately after the first collision/reset step. The first wait reduces it to $0.0875$. Subsequent collisions regenerate memory--reset coherences, while inter-cycle relaxation attenuates them. 

Importantly, these coherences do not provide a coherent-interference contribution to the terminal target polarization in the present protocol. In the computational basis, the Kraus operators of the complete cycle map (including the fixed compression permutation) have at most one nonzero entry in each row. Consequently, its diagonal output depends only on the diagonal input,
\begin{equation}
\operatorname{diag}[\mathcal C_j(\rho)] = \operatorname{diag}[\mathcal C_j(\Delta_4(\rho))],
\label{eq:populationclosure}
\end{equation}
where $\Delta_4$ denotes complete dephasing of the four retained qubits. The local waiting channel has the same population-closure property. As a numerical diagnostic, we inserted complete computational-basis dephasing of the entire retained state after every collision/reset step. The terminal polarization was unchanged to numerical precision: $0.908467$ for the optimized schedule and $0.901741$ for uniform waiting, both with and without this dephasing projection. This is a population-closure diagnostic rather than a gate-level stochastic dephasing model. Thus, the population vector evolves autonomously under the specified sequence. The front-loading mechanism is consequently the competition between relaxation-induced reshaping of memory--reset correlations and target relaxation, not the exploitation of coherent interference. The coherences are retained in the full density-matrix calculation because they characterize the quantum state and its correlations, but they are not the source of the reported polarization gain.

\subsection{Gradient decomposition and optimality condition}

Because the waiting generator is a sum of local contributions,
\begin{equation}
\mathcal L=\mathcal L_T+\mathcal L_{M_1}+\mathcal L_{M_2},
\end{equation}
the terminal-polarization sensitivity separates as
\begin{equation}
\boxed{g_k=g_k^{(T)}+g_k^{(M_1)}+g_k^{(M_2)},\qquad
 g_k^{(X)}=\Tr[O_k\mathcal L_X(\rho_k)].}
\label{eq:gradientdecomp}
\end{equation}
This decomposition identifies the competing physical contributions. The target term is approximately zero during the first wait because the target is at the bath polarization. At later intervals it is negative because the target is more polarized than the bath. The $M_2$ term is positive during the first three waits because local relaxation both restores the depleted $M_2$ marginal toward its bath value and suppresses memory--reset correlations, changing the joint populations presented to the next compression. During the first wait, the $M_2$ polarization rises from $0.28$ to $0.645$ while the target remains at $0.70$. The unselected $M_1$ contribution is negligible along the baseline optimum. At the final interval, no subsequent compression uses $M_2$, while $M_1$ remains close to its Gibbs state; the only appreciable term is then the negative target contribution.

\begin{table}[t]
\caption{Decomposition of the terminal-polarization gradient at the optimized baseline schedule. Entries are in units of $10^{-3}$ per unit waiting time. Interval $k$ follows cycle $k$; the next selected memory is $j_{k+1}$}
\label{tab:graddecomp}
\begin{ruledtabular}
\begin{tabular}{c c c c c c}
Interval $k$ & $\tau_k$ & $j_{k+1}$ & $g_k^{(T)}$ & $g_k^{(M_1)}$ & $g_k^{(M_2)}$ \\
\hline
1 & 3.137220 & 2 & $0.000000$ & $0.000000$ & $+0.378541$\\
2 & 0.724342 & 2 & $-1.028190$ & $0.000000$ & $+1.406731$\\
3 & 0.138438 & 2 & $-2.275911$ & $0.000000$ & $+2.654452$\\
4 & 0 & 1 & $-5.436509$ & $0.000000$ & $0.000000$\\
\end{tabular}
\end{ruledtabular}
\end{table}

The active waiting intervals satisfy $g_1\simeq g_2\simeq g_3=3.7854\times10^{-4}$, whereas the inactive final interval has $g_4=-5.4365\times10^{-3}$. The active-gradient spread is $2.34\times10^{-10}$, consistent with Eq.~\eqref{eq:kkt}. A finite-difference check using central differences for active intervals and a one-sided difference at the boundary gives a maximum gradient discrepancy of $4.38\times10^{-10}$.

\begin{figure}[t]
\centering
\includegraphics[width=0.82\textwidth]{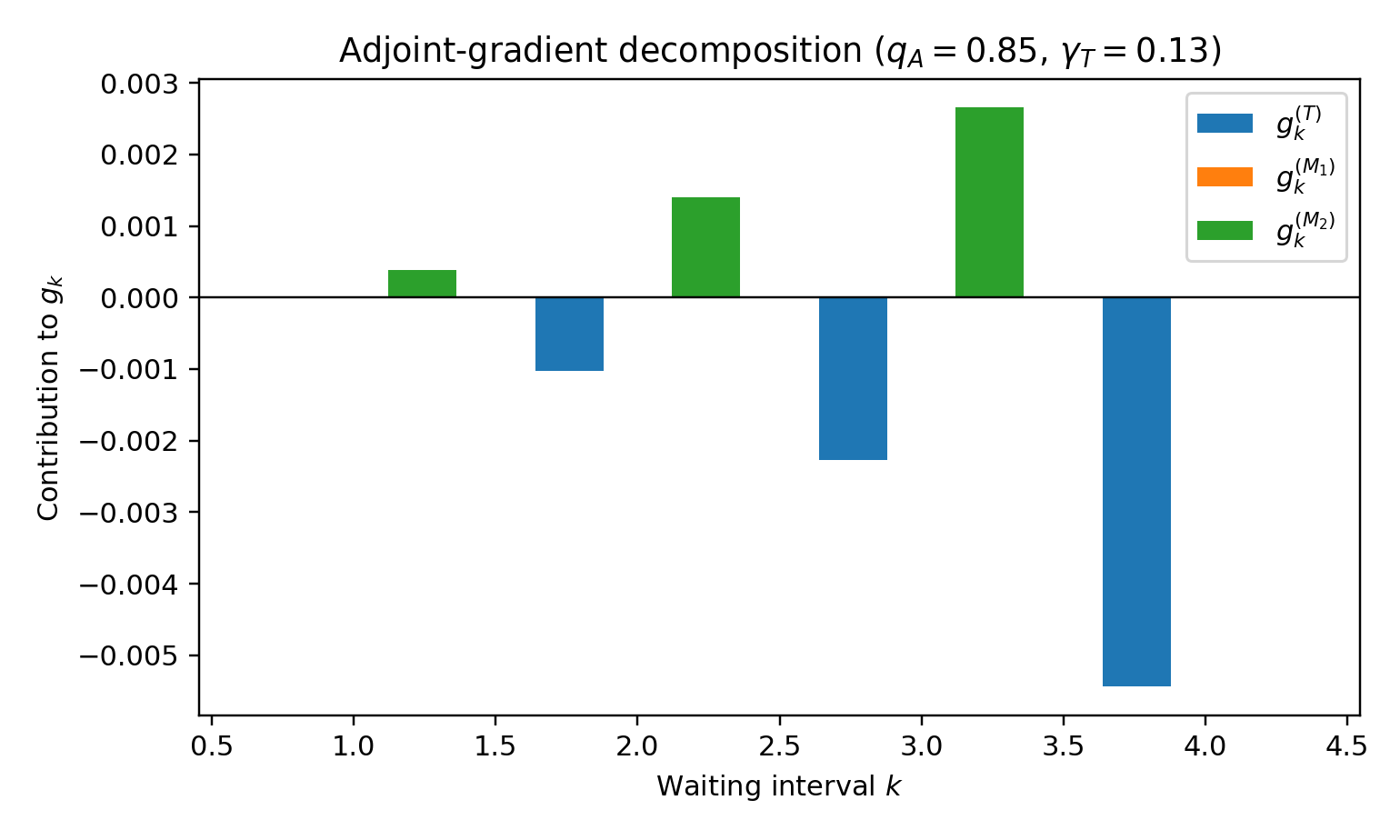}
\caption{Contributions of target and memory relaxation to the terminal-polarization gradient at each waiting interval for the optimized baseline schedule. Relaxation of correlations involving $M_2$ compensates target relaxation during intervals 2 and 3. The final interval has no positive correlation-relaxation contribution and is optimally zero}
\label{fig:graddecomp}
\end{figure}

\begin{figure}[t]
\centering
\includegraphics[width=0.82\textwidth]{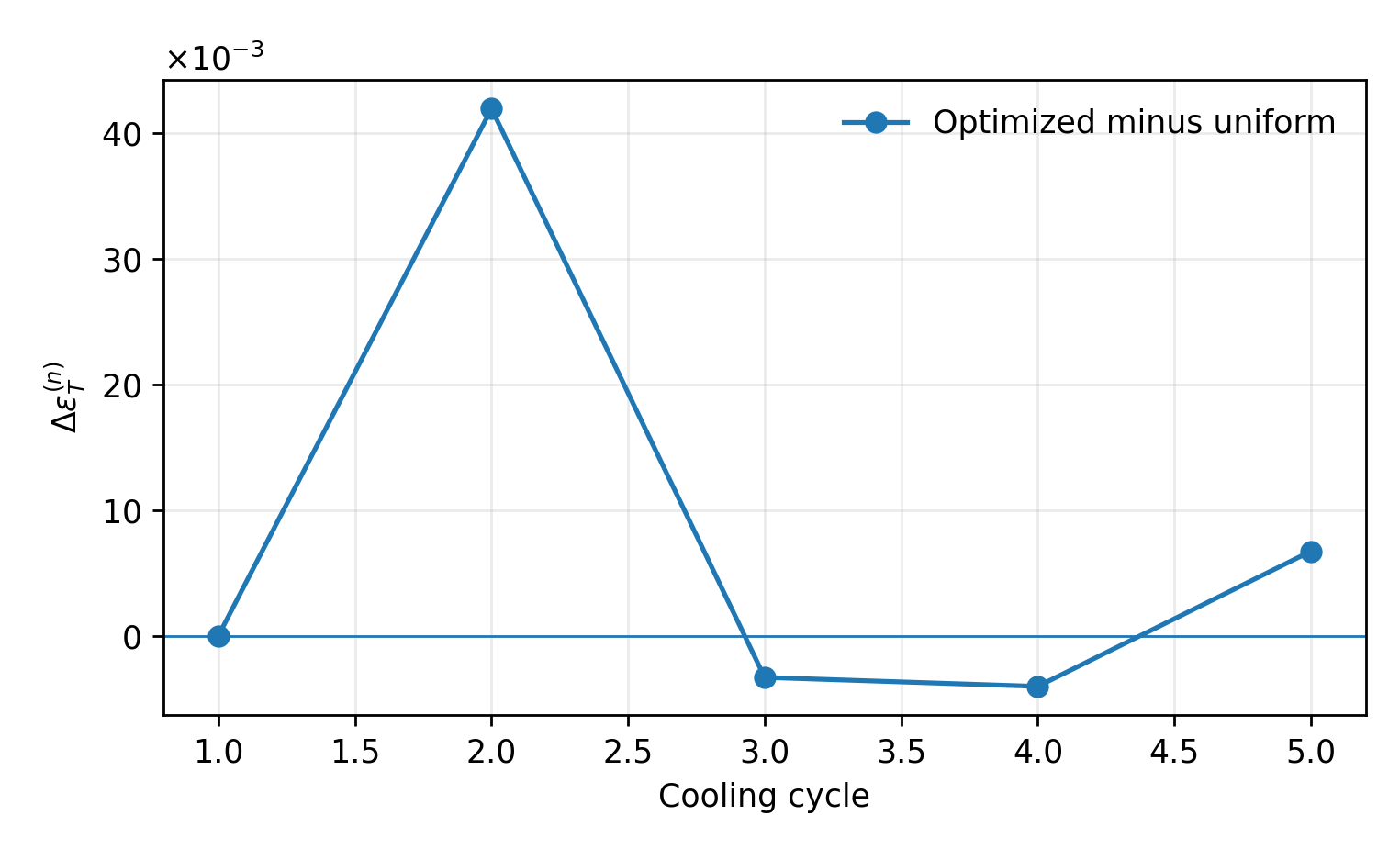}
\caption{Difference between optimized and uniform-wait target polarization at each cycle for the baseline parameters. The vertical axis shows $\Delta\eps_T^{(n)}=\eps_{T,\mathrm{opt}}^{(n)}-\eps_{T,\mathrm{uniform}}^{(n)}$, rather than the absolute polarization. Intermediate differences can be negative even though the terminal difference is positive}
\label{fig:deltatraj}
\end{figure}

\subsection{Dependence on target relaxation}

The target relaxation rate controls the competition that gives waiting-time allocation its physical significance. Table~\ref{tab:targetscan} summarizes five-cycle results for a sweep of $\gamma_T$, with $q_A=0.85$, $y=0.4$, $B=4$, and $(\gamma_1,\gamma_2)=(0.20,0.65)$. At each value, all 32 discrete memory-selection sequences were enumerated and the continuous waiting-time problem was refined for every sequence. The same sequence $(2,2,2,2,1)$ is selected throughout this sweep.

\begin{table}[t]
\caption{Target-relaxation dependence of the optimized waiting-time benefit. The ratio is $\gamma_T/\gamma_2$. For each rate, all 32 memory-selection sequences were refined; the uniform value uses the selected sequence at that rate}
\label{tab:targetscan}
\begin{ruledtabular}
\begin{tabular}{c c c c}
$\gamma_T/\gamma_2$ & $\eps_{T,\mathrm{uniform}}$ & $\eps_{T,\mathrm{opt}}$ & $\Delta\eps_T$\\
\hline
0.00 & 0.909738 & 0.911164 & 0.001426\\
0.01 & 0.909303 & 0.910952 & 0.001648\\
0.05 & 0.907603 & 0.910188 & 0.002585\\
0.10 & 0.905562 & 0.909417 & 0.003855\\
0.20 & 0.901741 & 0.908467 & 0.006726\\
\end{tabular}
\end{ruledtabular}
\end{table}

The gain increases over the tested range as target relaxation becomes more important. This trend is consistent with the gradient decomposition: nonuniform waiting places more relaxation time early, when the target is close to the bath polarization, and less time after the target has been cooled below the bath temperature. The absolute gain remains below one percentage point.

\begin{figure}[t]
\centering
\includegraphics[width=0.82\textwidth]{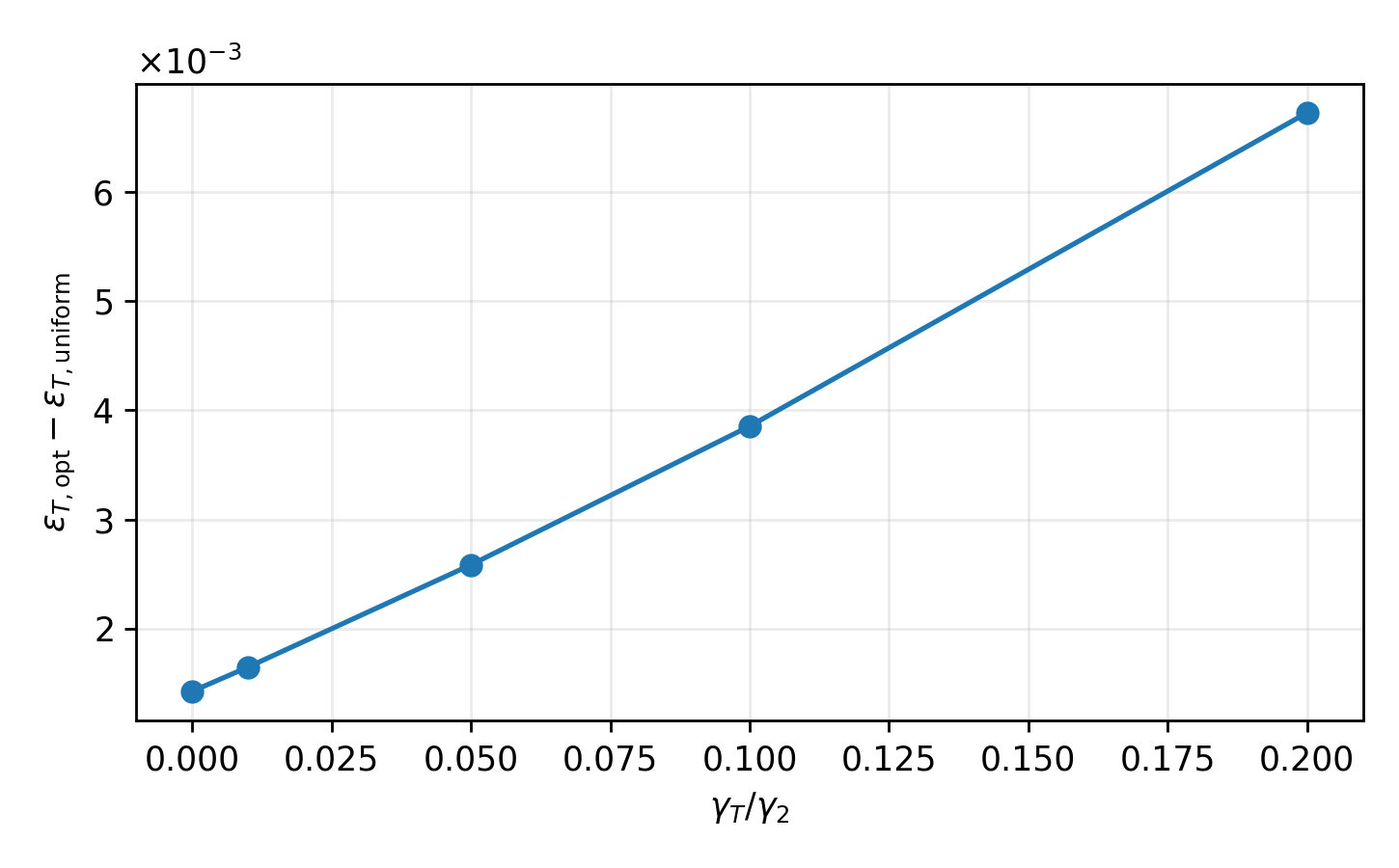}
\caption{Optimized-minus-uniform terminal-polarization gain as a function of $\gamma_T/\gamma_2$. The discrete memory-selection sequence and continuous waiting times are reoptimized at each point}
\label{fig:t1gain}
\end{figure}

\subsection{Collision strength and joint timing control}

The finite-collision baseline uses $y=0.4$; this value is a reference operating point, not a polarization optimum. At $\gamma_T=0.13$, the eleven-point grid $y=0,0.1,\ldots,1$ for the fixed sequence $(2,2,2,2,1)$ shows a monotonic decrease in optimized terminal polarization from $0.934762$ at $y=0$ to $0.700000$ at $y=1$. The baseline value at $y=0.4$ is $0.908467$. The waiting-time gain over uniform timing remains positive across the sampled interior values and vanishes at $y=1$.

To test the collision strength as a control variable, we jointly optimized $y\in[0,1]$ and the four waiting intervals for the baseline discrete sequence $(2,2,2,2,1)$. Five distinct initializations converged to the same boundary solution, $y^*=0$ and $\boldsymbol\tau^*=(4,0,0,0)$, with $\eps_T=0.93476237$. At this boundary the partial-SWAP is the identity; the subsequent SWAP transfers the fresh thermal ancilla directly into $R$. Hence $y=0$ is an ideal-replacement limit, not a finite memory--fresh-ancilla interaction. We do not hide this stronger reset limit inside the finite-collision baseline.

At $y=0$, we separately re-enumerated and continuously refined all $2^5=32$ memory sequences. The largest optimized polarization is again $0.93476237$ (attained by several sequences, including $(2,2,2,2,1)$); the best uniform-wait value over all 32 sequences is $0.92630023$. For the baseline sequence, uniform waiting gives $0.92448809$, so the timing gain at the joint $(y,\boldsymbol\tau)$ optimum is $0.01027428$. The best result in this conditional joint search is therefore associated with the reset-limit boundary. The physically distinct finite-collision result at $y=0.4$ remains $0.908467$ and is the appropriate reference for the main timing comparison.

\begin{figure}[t]
\centering
\includegraphics[width=0.82\textwidth]{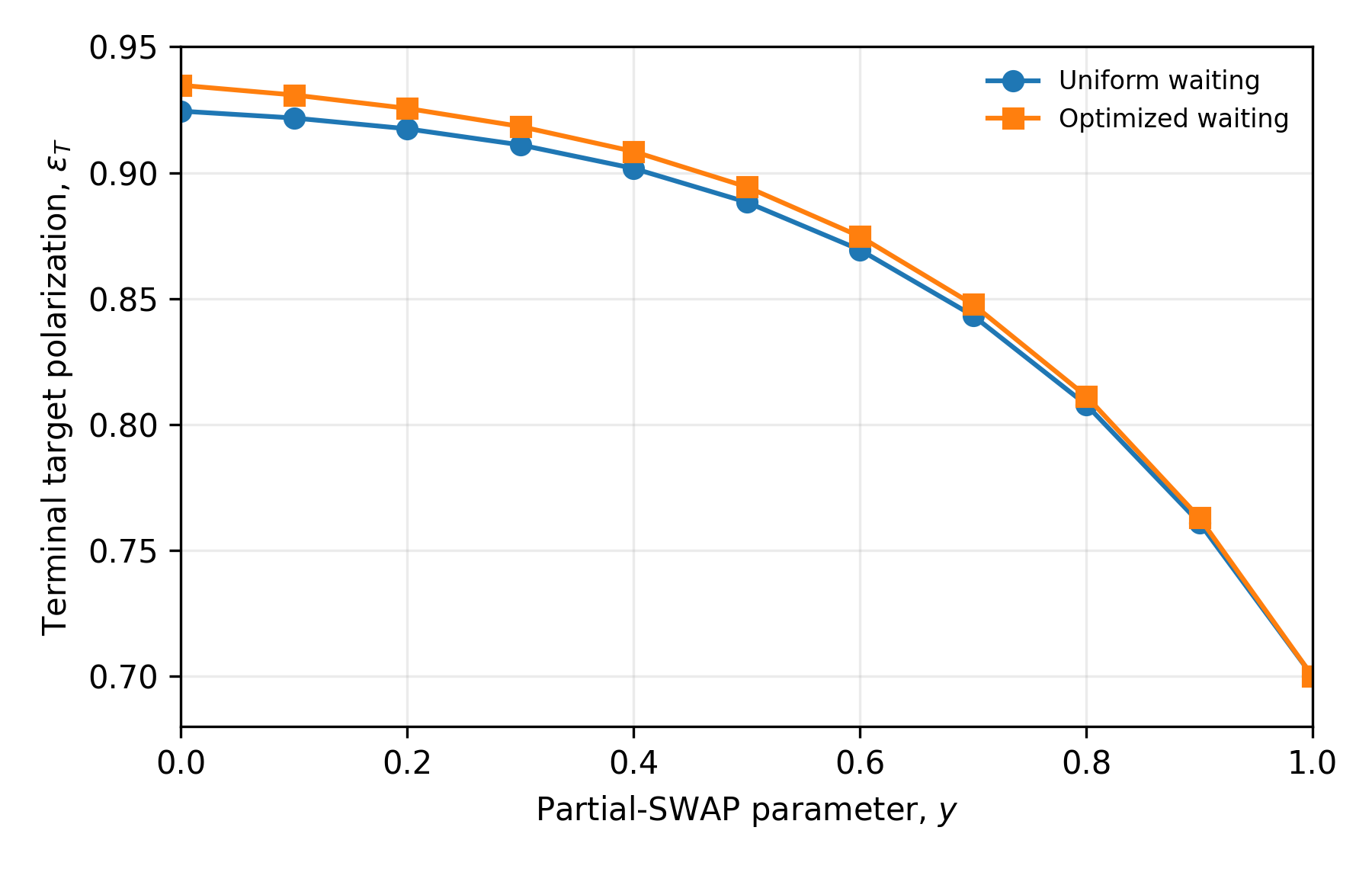}
\caption{Terminal target polarization versus the partial-SWAP strength $y$ for uniform and optimized waiting at $\gamma_T=0.13$, with memory sequence $(2,2,2,2,1)$ fixed. The $y=0$ endpoint is an ideal replacement limit: the partial-SWAP is the identity and the following SWAP replaces $R$ by the fresh thermal ancilla}
\label{fig:yscan}
\end{figure}

\subsection{Equal-memory-rate ablation}

To separate the timing effect from the baseline rate asymmetry, we set $\gamma_1=\gamma_2=0.425$, preserving the sum $\gamma_1+\gamma_2=0.85$ while leaving $\gamma_T=0.13$, $q_A=0.85$, $y=0.4$, and $B=4$ unchanged. All 32 five-cycle memory sequences were re-enumerated and their waiting vectors refined. The best result is shared by the symmetry-related sequences $(1,1,1,1,2)$ and $(2,2,2,2,1)$: uniform waiting gives $0.90040676$, while the optimized schedule $(4,0,0,0)$ gives $0.90761768$, a gain of $7.21\times10^{-3}$. Thus unequal memory rates are not necessary for a timing gain of the observed size. The asymmetry in the baseline selects which memory is preferentially used; it is not the sole origin of front-loaded waiting.

\begin{table}[t]
\caption{Five-cycle equal-memory-rate ablation. The two listed sequences are symmetry-related and attain the same optimized value within numerical precision}
\label{tab:equalrates}
\begin{ruledtabular}
\begin{tabular}{c c c c}
$(\gamma_1,\gamma_2)$ & Sequence & $\eps_{T,\rm unif}$ & $\eps_{T,\rm opt}$ \\
\hline
$(0.425,0.425)$ & $(1,1,1,1,2)$ & $0.900407$ & $0.907618$ \\
$(0.425,0.425)$ & $(2,2,2,2,1)$ & $0.900407$ & $0.907618$ \\
\end{tabular}
\end{ruledtabular}
\end{table}

We also examine four corners of the $(q_A,y)$ plane at $\gamma_T=0.0325$. At each corner, all 32 memory-selection sequences were continuously refined. The best sequence was $(2,2,2,2,1)$ in all four cases. The gains range from $7.90\times10^{-4}$ to $4.48\times10^{-3}$, as summarized in Table~\ref{tab:corners}.

\begin{table}[t]
\caption{Five-cycle parameter-corner robustness at $\gamma_T=0.0325$. All 32 memory-selection sequences were continuously refined at each corner}
\label{tab:corners}
\begin{ruledtabular}
\begin{tabular}{c c c c c}
$q_A$ & $y$ & $\eps_{\rm unif}$ & $\eps_{\rm opt}$ & Gain\\
\hline
0.80 & 0.20 & 0.854715 & 0.859193 & 0.004478\\
0.80 & 0.70 & 0.761699 & 0.763646 & 0.001947\\
0.90 & 0.20 & 0.968856 & 0.970321 & 0.001465\\
0.90 & 0.70 & 0.916003 & 0.916794 & 0.000790\\
\end{tabular}
\end{ruledtabular}
\end{table}

\subsection{Longer horizons and threshold-independent polarization scan}

For each $N=8,10,12$, all $2^N$ memory sequences were ranked using uniform waiting. The same five highest-ranked sequences were then continuously refined at every horizon, using the same five-start SLSQP procedure and convergence tolerances. The uniform-wait ranking is exhaustive; the continuous refinement is deliberately a top-five search and is not a proof of the global mixed discrete--continuous optimum. The rank of the best refined sequence is therefore reported explicitly in Table~\ref{tab:long}.

\begin{table}[t]
\caption{All five candidates refined at each longer horizon, listed by their exhaustive uniform-wait rank. Parameters are $q_A=0.85$, $y=0.4$, $(\gamma_T,\gamma_1,\gamma_2)=(0.13,0.20,0.65)$, and $B=4$. The refined values are restricted to these five candidates and are not global mixed discrete--continuous optima.}
\label{tab:long}
\begin{ruledtabular}
\scriptsize
\begin{tabular}{c c c c c c}
$N$ & Uniform rank & Sequence & $\epsilon_{\rm unif}$ & $\epsilon_{\rm refined}$ & Gain \\
\hline
8 & 1 & 22222221 & 0.923858 & 0.931491 & 0.007632 \\
8 & 2 & 11111112 & 0.922810 & 0.930866 & 0.008056 \\
8 & 3 & 22222212 & 0.920627 & 0.926515 & 0.005888 \\
8 & 4 & 22222112 & 0.920311 & 0.925293 & 0.004982 \\
8 & 5 & 22221112 & 0.920297 & 0.926668 & 0.006371 \\
10 & 1 & 2222222221 & 0.929179 & 0.936283 & 0.007105 \\
10 & 2 & 1111111112 & 0.928664 & 0.936029 & 0.007364 \\
10 & 3 & 1222221221 & 0.927190 & 0.934374 & 0.007184 \\
10 & 4 & 2222222212 & 0.927039 & 0.934238 & 0.007199 \\
10 & 5 & 1222222121 & 0.926930 & 0.934990 & 0.008060 \\
12 & 1 & 222222222221 & 0.931872 & 0.938243 & 0.006370 \\
12 & 2 & 111111111112 & 0.931606 & 0.938139 & 0.006532 \\
12 & 3 & 122222212221 & 0.931594 & 0.938326 & 0.006731 \\
12 & 4 & 122222122221 & 0.931390 & 0.937322 & 0.005932 \\
12 & 5 & 122222221221 & 0.931344 & 0.938690 & 0.007346 \\
\end{tabular}
\end{ruledtabular}
\end{table}

Table~\ref{tab:long} reports all five refined candidates and their uniform-wait ranks for each horizon, rather than only the winning row. The largest values found are $0.931491$ (rank 1) at $N=8$, $0.936283$ (rank 1) at $N=10$, and $0.938690$ (rank 5) at $N=12$. At $N=12$, the rank-5 sequence $(1,2,2,2,2,2,2,2,1,2,2,1)$ exceeds the rank-1 refinement, $0.938243$. Since candidates outside the top five were not continuously refined, each listed best top-five value is a lower bound on the best value obtainable by unrestricted continuous refinement over all discrete sequences; the $N=12$ value in particular is not a global mixed discrete--continuous optimum. The uniform-wait ranking itself is exhaustive. The timing gain relative to uniform waiting on the refined winning sequence at $N=12$ is $0.007346$, whereas the difference from the best uniform-wait sequence is $0.006818$.

\begin{figure}[t]
\centering
\includegraphics[width=0.82\textwidth]{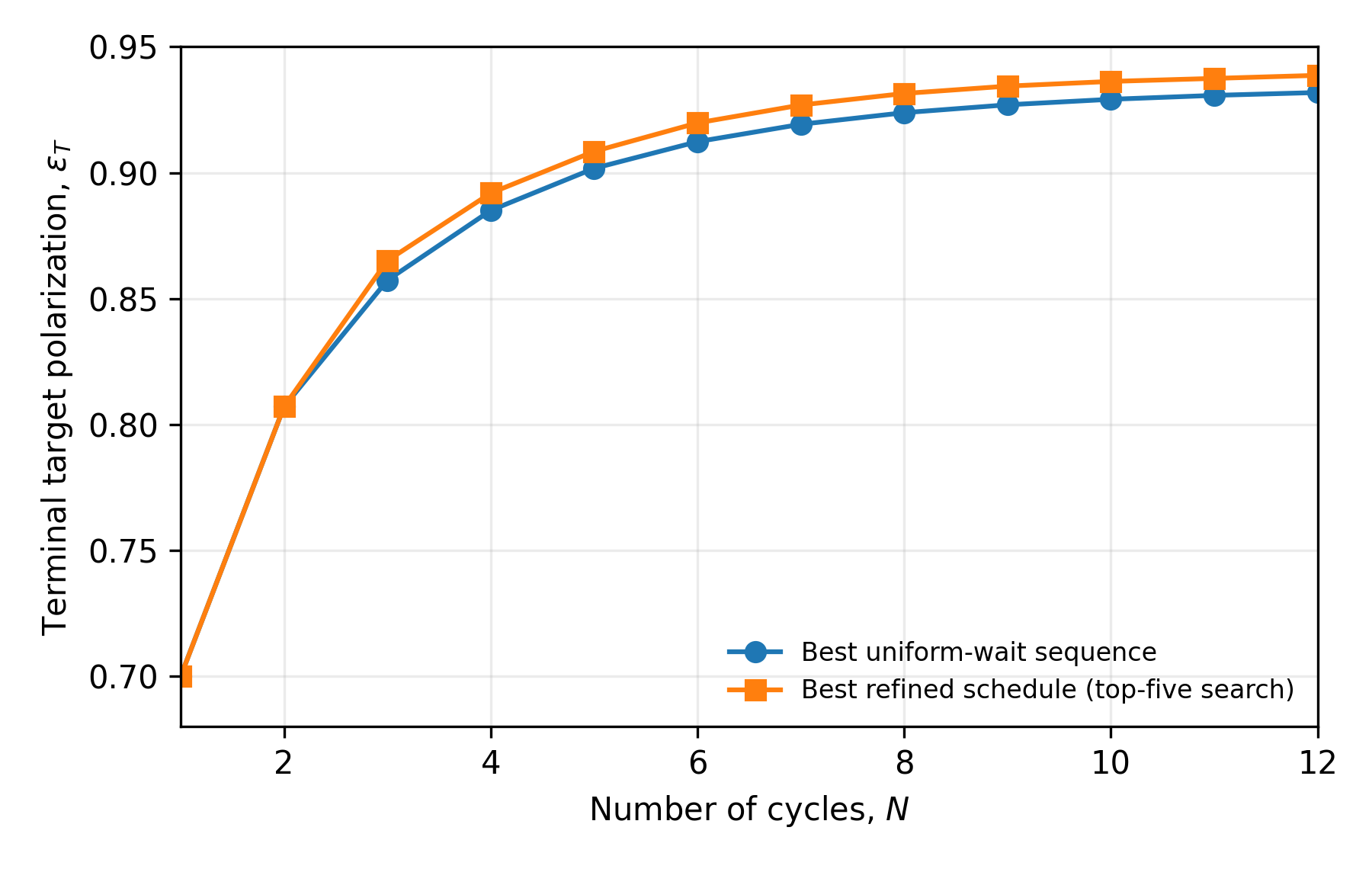}
\caption{Terminal target polarization versus cycle count for the baseline parameters. The uniform-wait curve is exhaustive over all $2^N$ memory sequences. The optimized curve is the best result after continuous refinement of the five highest-ranked uniform-wait sequences at each $N$ (all candidates for the shortest horizons where fewer than five exist). At $N=12$ the winner is uniform-rank 5. The optimized curve is a controlled candidate search, not a certified global discrete--continuous optimum}
\label{fig:polarizationcycles}
\end{figure}

\subsection{Computational scaling and scope}
For $n$ retained qubits, a dense density-matrix representation has dimension $2^n\times2^n$ and requires $O(4^n)$ complex storage. Explicitly constructing a superoperator acting on vectorized density matrices would require $O(16^n)$ storage; our implementation avoids this additional cost by applying local Kraus maps and their adjoints directly to the density matrix. The population-closure relation in Eq.~\eqref{eq:populationclosure} gives an important qualification: if only the target polarization is required, the dynamics can be propagated exactly with a $2^n$-component population vector, requiring $O(2^n)$ storage. The full density matrix is retained in this work to evaluate off-diagonal coherences and quantum mutual information. The adjoint method reduces repeated forward calculations needed for derivatives with respect to waiting intervals, but it does not remove the exponential scaling of either representation. A separate combinatorial cost arises from the $2^N$ possible memory-selection sequences for $N$ cycles. The present calculations therefore establish a method for few-qubit finite-memory devices (four retained qubits here), not a demonstrated scalable algorithm for large HBAC registers. Tensor-network, low-rank, or other structure-exploiting representations would be needed for larger retained registers and are beyond the scope of this work.

\section{Benchmarks under alternative compression and reset assumptions}
\label{sec:benchmarks}

The five-cycle values in Table~\ref{tab:allbench} calibrate the restricted collision architecture against controls with different compression and reset resources. All rows use $q_A=0.85$, $B=4$, and the baseline waiting rates; optimized entries reoptimize their own waiting vector. They are not equal-hardware comparisons.

\begin{table}[t]
\caption{Five-cycle calibration benchmarks at $q_A=0.85$, $B=4$, and $(\gamma_T,\gamma_1,\gamma_2)=(0.13,0.20,0.65)$. Each optimized entry optimizes only the waiting vector for the named protocol}
\label{tab:allbench}
\begin{ruledtabular}
\begin{tabular}{>{\raggedright\arraybackslash}p{0.25\textwidth}>{\raggedright\arraybackslash}p{0.41\textwidth}cc}
Protocol & Compression/reset control & Uniform & Optimized \\
\hline
Fixed selected-memory collision & Fixed $U_c$; partial-SWAP and reset-SWAP & 0.901741 & 0.908467 \\
Local population sort, same collision map & State-dependent local sort; same collisions & 0.917389 & 0.925974 \\
Three-qubit PPA ($M_1$) & Online sort; ideal thermal reset of $R$ & 0.914958 & 0.925703 \\
Three-qubit PPA ($M_2$) & Online sort; ideal thermal reset of $R$ & 0.920966 & 0.930227 \\
Four-qubit PPA & Online four-qubit sort; ideal thermal reset of $R$ & 0.958676 & 0.971719 \\
Taranto-inspired step-wise sorter & Unrestricted global $V$--$W$ spectral rearrangements & 0.966976 & 0.979023 \\
\end{tabular}
\end{ruledtabular}
\end{table}

The benchmark operations are specified here to make the different control resources explicit. In the local-sort control, before every collision cycle the diagonal of the reduced active-triple state on $(T,M_{j_n},R)$ is sorted in descending order over its eight computational-basis populations, with stable basis-order tie breaking. The corresponding state-dependent permutation is applied to that triple (and the identity to the spectator memory); the same partial-SWAP between $M_{j_n}$ and a fresh ancilla, followed by the same reset-SWAP between $R$ and that ancilla, is then applied. The memory sequence remains $(2,2,2,2,1)$, and the target and both memories undergo the same finite-temperature waiting map as in the fixed-permutation model. Its wait vector is optimized for the same terminal-polarization objective and total budget $B=4$. Because the sorting permutation depends on the state and changes discontinuously at population crossings, this benchmark uses SLSQP with its numerical finite-difference gradient, from 13 starts (uniform, four vertices, and eight Dirichlet points generated with seed 42), with \texttt{maxiter=160} and \texttt{ftol=2e-13}.

For three-qubit PPA, the sorted population vector contains $(T,M_1,R)$ or $(T,M_2,R)$, respectively (eight populations). For four-qubit PPA it contains $(T,M_1,M_2,R)$ (16 populations). At each step, all populations in the relevant vector are sorted in descending order; adjacent pairs are summed and the reset register is re-prepared immediately in $\tau_A=\mathrm{diag}(q_A,1-q_A)$. Thus, these rows use online partner-pairing compression and ideal thermal replacement of $R$, not the finite partial-SWAP/reset-SWAP sequence. Between cycles, the target relaxes at $\gamma_T$ and each work qubit included in the PPA register relaxes at its assigned memory rate ($\gamma_1$ for $M_1$ or $\gamma_2$ for $M_2$); a spectator memory in a three-qubit PPA comparator is not part of that comparator's work register. The reset register $R$ is replaced immediately after each sort and is not included in the waiting map. Each PPA wait vector is optimized independently for the same terminal-polarization objective and the same total budget $B=4$. The PPA SLSQP searches use ten starts (uniform, four vertices, and five Dirichlet points generated with seed 23), a numerical finite-difference gradient, \texttt{maxiter=120}, and \texttt{ftol=1e-12}.

The Taranto-inspired step-wise $V$--$W$ comparator instead appends a fresh thermal ancilla to the retained four-qubit register, globally sorts all 32 eigenvalues of the five-qubit joint state (the state is diagonal in this calculation), and traces out the fresh ancilla by summing adjacent pairs. It then globally rearranges the 16 retained eigenvalues so that the largest eight occupy the target-ground subspace ($T=0$). This pair of unrestricted spectral rearrangements is repeated at each cycle. Between cycles the same finite-temperature waiting map is applied to $T,M_1,M_2$, while $R$ is isolated. The comparator is inspired by the step-wise $V$--$W$ construction in Ref.~\citep{Taranto2020}, but it is not the same hardware protocol: it has unrestricted global rearrangements and no partial-SWAP/reset-SWAP collision. Its waiting vector is optimized separately for the same terminal-polarization objective and $B=4$, using ten-start SLSQP with the same numerical finite-difference gradient, \texttt{maxiter=120}, and \texttt{ftol=1e-12} settings as the PPA rows. For $V$--$W$, the ten starts comprise the uniform allocation, all four simplex vertices, and five Dirichlet allocations generated with seed 29.

Thus, all optimized benchmark rows share the five-cycle horizon, ancilla purity $q_A$, total waiting budget, finite target-relaxation rate, and terminal target-polarization objective, but they do not share the compression or reset controls. These stronger controls attain higher polarization and are included only to calibrate the restricted collision architecture; they are not equal-hardware competitors or protocols that the timing strategy is claimed to beat. State-estimation and permutation-synthesis costs are not included.

\section{Operational implications and thermodynamic diagnostics}
\label{sec:operational}

\subsection{Threshold-dependent cycle savings}

A cycle-saving statement depends on the target polarization $\eps_T^*$, not only on the protocol. Define $N_{\rm u}(\eps_T^*)$ as the first cycle count at which the best uniform-wait sequence crosses the threshold, and $N_{\rm f5}(\eps_T^*)$ as the first crossing on the top-five-refined curve in Fig.~\ref{fig:polarizationcycles}. The corresponding saving is $\Delta N(\eps_T^*)=N_{\rm u}-N_{\rm f5}$ when both crossings occur in the scanned interval. Table~\ref{tab:threshold} gives representative cuts. The uniform-wait values are exhaustive over all $2^N$ sequences; the refined values inherit the top-five-search qualification stated in the figure caption.

\begin{table}[t]
\caption{Illustrative threshold-dependent cycle counts for the baseline scan. $N_{\rm f5}$ is based on the best refined result among the five highest-ranked uniform-wait sequences at each horizon; $N_{\rm u}$ is exhaustive. A $>$ sign means the threshold was not reached for $N\leq12$}
\label{tab:threshold}
\begin{ruledtabular}
\begin{tabular}{c c c c}
$\eps_T^*$ & $N_{\rm f5}$ & $N_{\rm u}$ & $\Delta N$ \\
\hline
0.900 & 5 & 5 & 0 \\
0.905 & 5 & 6 & 1 \\
0.915 & 6 & 7 & 1 \\
0.925 & 7 & 9 & 2 \\
0.930 & 8 & 11 & 3 \\
0.935 & 10 & $>12$ & $\geq3$ \\
0.938 & 12 & $>12$ & $\geq1$ \\
\end{tabular}
\end{ruledtabular}
\end{table}

In particular, the often-quoted one-cycle saving at $\eps_T^*=0.905$ is specific to the five-cycle gap: it occurs only for thresholds in $0.901741<\eps_T^*\leq0.908467$, where the optimized five-cycle schedule crosses but the uniform five-cycle schedule does not. It is not a threshold-independent property of the protocol. If each active cycle takes duration $t_{\rm cyc}$ and the waiting budget remains $B$, the model gives $T_{\rm tot}=B+Nt_{\rm cyc}$; a cycle saving translates into a time saving only if the physical cycle implementation is unchanged.

For the baseline polarization difference $\Delta\eps_T=0.00672594$, an ideal projective measurement of $Z_T$ gives the shot-noise estimate
\begin{equation}
S=\frac{25\left[(1-\eps_1^2)+(1-\eps_2^2)\right]}{(\eps_2-\eps_1)^2}
\label{eq:shots}
\end{equation}
for a five-standard-deviation comparison using $S$ independent shots per protocol. This gives approximately $2.0\times10^5$ shots per protocol for the baseline gain. In the target-protected limit, where the gain is $1.43\times10^{-3}$, the corresponding ideal estimate is about $4.2\times10^6$ shots per protocol. These are ideal statistical lower bounds and exclude state-preparation, gate, readout, calibration, and drift errors. Unless those errors are made substantially smaller than the ideal shot-noise scale, the predicted timing gain would be obscured by experimental polarization uncertainty.

The earlier basis-transposition count is omitted: without compilation into a specified native gate set, connectivity, and error model, it is not a meaningful gate-count or control-complexity comparison.

\subsection{Reset-register noise sensitivity}
We performed an additional sensitivity test in which a local error channel is applied to the reset register $R$ exactly once after each nonterminal collision/reset step and before the subsequent waiting interval. The parameter $p$ is the probability of this one inter-cycle channel application; it is not a per-gate error probability or a rate per unit time. We considered a bit-flip channel,
\begin{equation}
\mathcal E_{\mathrm{bf}}^{(p)}(\rho)=(1-p)\rho+pX_R\rho X_R,
\end{equation}
and a qubit depolarizing channel with total nonidentity Pauli probability $p$,
\begin{equation}
\mathcal E_{\mathrm{dep}}^{(p)}(\rho)=(1-p)\rho+\frac{p}{3}\sum_{P\in\{X,Y,Z\}}P_R\rho P_R.
\end{equation}
At each value of $p$, the four waiting times were reoptimized for the baseline discrete sequence $(2,2,2,2,1)$; the uniform reference uses the same sequence and budget. The terminal interval remains inactive throughout the tested range, although increasing $p$ shifts some waiting time from the first interval toward the second and third intervals. At $p=10^{-3}$, the polarization gain is $6.71\times10^{-3}$ for either error model, essentially unchanged from the noiseless value $6.73\times10^{-3}$. Even at $p=0.05$ per inter-cycle reset-register error channel, the gains remain $6.10\times10^{-3}$ (bit flip) and $6.22\times10^{-3}$ (depolarizing), although both protocols have lower absolute polarization. The full scan, including $p=0.01$ and $0.10$, is listed in Table~\ref{tab:resetnoise}.

\begin{table}[t]
\caption{Reset-register noise sensitivity for the baseline sequence $(2,2,2,2,1)$, with $q_A=0.85$, $y=0.4$, $B=4$, and $(\gamma_T,\gamma_1,\gamma_2)=(0.13,0.20,0.65)$. At every $p$, the waiting vector is reoptimized; the uniform reference uses $(1,1,1,1)$. The channel is applied to $R$ only between cycles.}
\label{tab:resetnoise}
\begin{ruledtabular}
\begin{tabular}{l c c c c}
Noise model & $p$ & $\epsilon_{T,\rm unif}$ & $\epsilon_{T,\rm opt}$ & Gain \\
\hline
Bit flip & $10^{-3}$ & 0.901220 & 0.907926 & 0.006706 \\
Bit flip & $10^{-2}$ & 0.896532 & 0.903071 & 0.006538 \\
Bit flip & $5\times10^{-2}$ & 0.875669 & 0.881765 & 0.006096 \\
Bit flip & $10^{-1}$ & 0.849464 & 0.855623 & 0.006159 \\
Depolarizing & $10^{-3}$ & 0.901394 & 0.908106 & 0.006712 \\
Depolarizing & $10^{-2}$ & 0.898269 & 0.904866 & 0.006597 \\
Depolarizing & $5\times10^{-2}$ & 0.884369 & 0.890593 & 0.006224 \\
Depolarizing & $10^{-1}$ & 0.866953 & 0.872998 & 0.006045 \\
\end{tabular}
\end{ruledtabular}
\end{table}

The restricted two-slot policy $(t,B-t,0,0)$ also retains a positive gain over uniform waiting in the same scan, although this gain decreases at the largest bit-flip rate. This test is deliberately limited to local errors on $R$ between cycles; it is not a gate-level noise simulation. Errors in the fixed compression permutation, partial-SWAP, reset-SWAP, or measurement are not included. It therefore shows that the timing advantage is not erased by the tested reset-register channels, but it does not establish robustness to general hardware noise or change the ideal-shot lower-bound qualification in Sec.~\ref{sec:operational}.

\subsection{Compression work and retained-register free-energy decrease}

For equal energy gaps, the retained-register Hamiltonian is
\begin{equation}
H_{TM_1M_2R}=\Delta(n_T+n_{M_1}+n_{M_2}+n_R),\qquad n_X=\ket1_X\bra1.
\label{eq:H}
\end{equation}
The partial-SWAP collision and reset SWAP are energy conserving. The fixed compression permutation is not: only the exchange $\ket{011}\leftrightarrow\ket{100}$ changes the total excitation number. If $p_{011}^{(n)}$ and $p_{100}^{(n)}$ are the corresponding populations immediately before compression in cycle $n$, the mean work supplied to that compression operation is
\begin{equation}
W_n^{\mathrm{comp}}=\Delta\left(p_{100}^{(n)}-p_{011}^{(n)}\right)
=\frac{\Delta}{2}\left(\eps_{T,c}^{(n)}-\eps_{T,\mathrm{in}}^{(n)}\right),
\label{eq:Wcycle}
\end{equation}
where $\eps_{T,c}^{(n)}$ is the target polarization immediately after compression and $\eps_{T,\mathrm{in}}^{(n)}$ is its value immediately before compression. The total compression work is
\begin{equation}
W_{\mathrm{comp}}^{(N)}=\frac{\Delta}{2}\sum_{n=1}^{N}
\left(\eps_{T,c}^{(n)}-\eps_{T,\mathrm{in}}^{(n)}\right).
\label{eq:Wtotal}
\end{equation}
With target relaxation between cycles, this is not equal to $\Delta\eps_T^{(N)}/2$. Instead,
\begin{equation}
\frac{2W_{\mathrm{comp}}^{(N)}}{\Delta}=\eps_T^{(N)}-\eps_T^{(0)}
-\sum_{k=1}^{N-1}\left[\eps_{T,\mathrm{in}}^{(k+1)}-\eps_{T,c}^{(k)}\right].
\label{eq:Wtelescoping}
\end{equation}
The last term contains the target-polarization changes during the inter-cycle waits. At the baseline point, $W_{\mathrm{comp}}/\Delta=0.459547$ for optimized waiting, compared with $0.472140$ for uniform waiting. This is the mean work of the modeled compression permutation, not the total work cost of an experimental implementation.

Let $\tau_{\rm ref}=\tau(q_A)^{\otimes4}$ on $TM_1M_2R$. We define the cumulative retained-register relaxation diagnostic
\begin{equation}
\Sigma_{\mathrm{rel}}=\sum_{k=1}^{N-1}\left[
D(\bar\rho_k\Vert\tau_{\rm ref})-D(\rho_k\Vert\tau_{\rm ref})\right],
\label{eq:sigma}
\end{equation}
where $D(\rho\Vert\sigma)=\Tr[\rho(\ln\rho-\ln\sigma)]$. Since the waiting channel is Gibbs preserving on $T,M_1,M_2$ and acts trivially on $R$, contractivity of relative entropy gives $\Sigma_{\mathrm{rel}}\geq0$. For a common temperature and Hamiltonian, $k_BT\Sigma_{\mathrm{rel}}$ is the decrease of the retained-register nonequilibrium free energy during the modeled waiting intervals.

This quantity is not the total entropy production of the global process. A global balance would require an explicit bath dilation and a treatment of correlations among the outgoing ancillas. We therefore use $\Sigma_{\mathrm{rel}}$ only as a retained-register free-energy-dissipation diagnostic. At the baseline point, $\Sigma_{\mathrm{rel}}=0.295233$ nats for optimized waiting and $0.236984$ nats for uniform waiting. Thus, the optimized schedule gives higher terminal polarization and lower compression work, but a larger decrease of retained-register nonequilibrium free energy during relaxation.

\begin{figure}[t]
\centering
\includegraphics[width=0.82\textwidth]{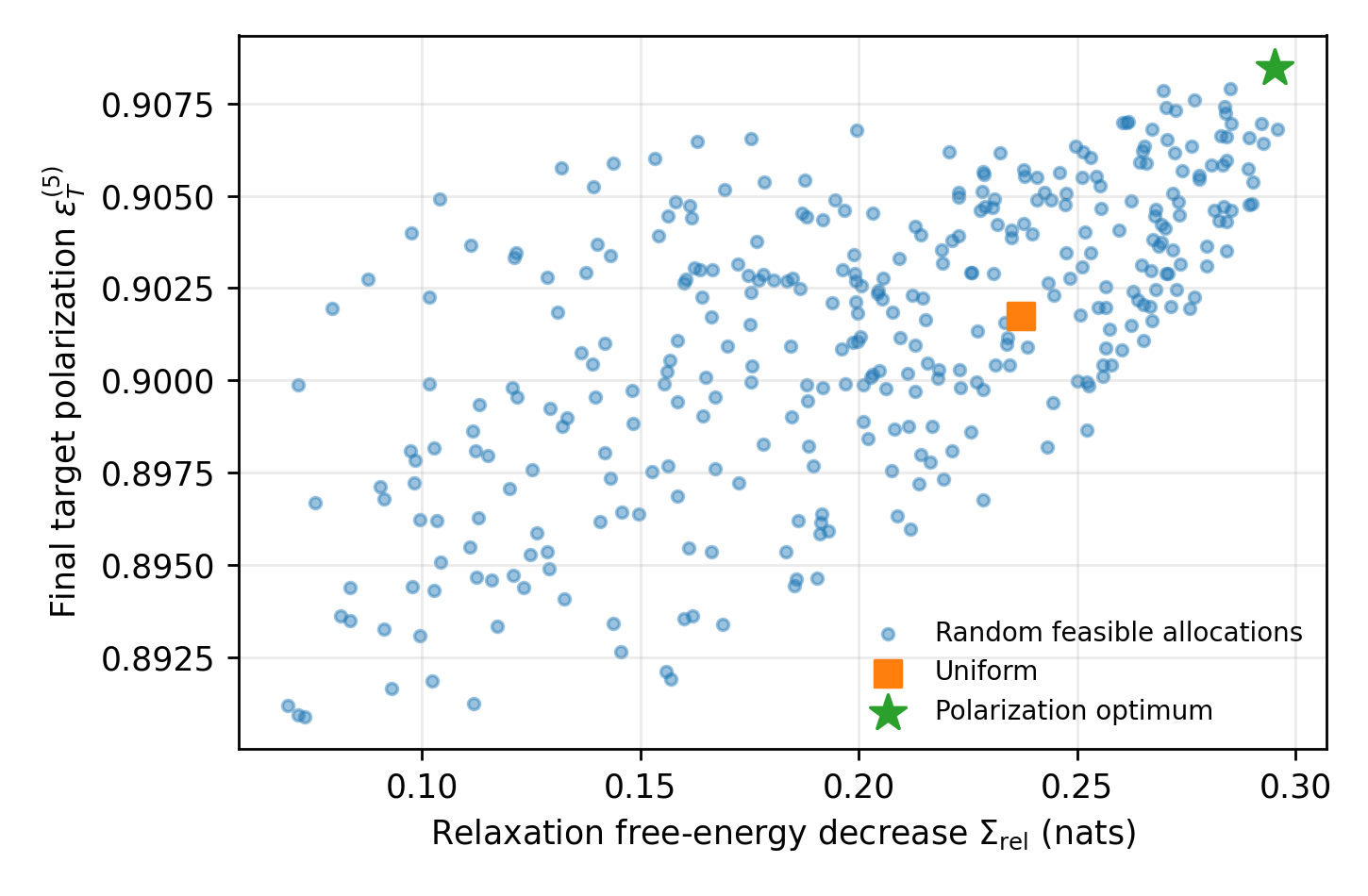}
\caption{Final target polarization versus retained-register free-energy decrease for random feasible waiting allocations with fixed sequence $(2,2,2,2,1)$ and total waiting time $B=4$. Uniform waiting and the polarization-maximizing schedule are marked. The scatter is illustrative and is not a certified Pareto frontier}
\label{fig:tradeoff}
\end{figure}

\section{Discussion and limitations}
\label{sec:discussion}

The numerical result is a model-specific timing effect in the prescribed collision map. At the baseline point, the first wait jointly rethermalizes the depleted $M_2$ marginal toward the bath and attenuates correlations with $R$, reshaping the populations available to the next compression while the target remains at its bath polarization. The single-site test identifies $M_2$ relaxation as the source of the population imbalance, but the present calculations do not isolate an independent causal contribution from correlation reduction while holding the marginal fixed. Later waits face an increasingly strong competition from target thermalization. The adjoint decomposition identifies these competing contributions, but the front-loaded-policy test shows that the baseline gain does not require the full four-variable schedule: a two-slot policy captures $99.77\%$ of it, and placing the entire budget in the first interval captures $95.64\%$. The adjoint method is consequently best viewed as a verification and sensitivity tool for this model, rather than as evidence of a practically important high-dimensional scheduling advantage.

The equal-rate ablation shows that the timing gain does not rely on $\gamma_1\ne\gamma_2$. Removing the asymmetry while preserving $\gamma_1+\gamma_2$ leaves a gain of $7.21\times10^{-3}$; the asymmetry instead determines which memory label is selected along the baseline optimum. The collision-strength test is also important for interpreting the headline value. Joint optimization of $y$ and waiting times for the baseline discrete sequence selects $y=0$, which removes the direct partial-SWAP and turns the following SWAP into ideal replacement of $R$. Exhaustive optimization over all 32 memory sequences at that boundary confirms the same maximum polarization. The joint continuous search over $y$ was conditioned on the baseline memory sequence; we do not claim a global joint optimum over all discrete sequences, all $y$, and all waiting vectors. The two physical regimes are reported separately.

The longer-horizon scan is exhaustive in its uniform-wait ranking, but continuous refinement is limited to the five highest-ranked sequences at each $N$. The winner remains rank 1 at $N=8$ and $N=10$, but is rank 5 at $N=12$. Accordingly, the reported $N=12$ refined value is a lower bound on the best mixed discrete--continuous value: a sequence outside the top five could perform better. No global mixed discrete--continuous optimum is claimed at the longer horizons. The threshold scan makes the dependence of cycle savings on the requested polarization explicit. The full coherence and correlation diagnostics require an exact density matrix with $O(4^n)$ storage for $n$ retained qubits; explicit storage of the associated superoperator would scale as $O(16^n)$. For target polarization alone, Eq.~\eqref{eq:populationclosure} permits an exact $2^n$-component population representation. In addition, exhaustive enumeration of memory sequences scales as $2^N$ with cycle number $N$. The present results should therefore be interpreted as a few-qubit analysis, not a demonstration of scalability to large HBAC registers. Similarly, PPA and the Taranto-inspired spectral sorter are calibration references with ideal reset or unrestricted rearrangement controls, not equal-hardware competitors. They attain higher polarization, and the present timing result is not claimed to outperform them.

The quantum mutual information reported in the cycle diagnostics is computed from reduced density matrices using von Neumann entropy, not from basis-population Shannon entropies. The polarization--free-energy scatter remains illustrative and is not a certified Pareto frontier. The quantity $\Sigma_{\rm rel}$ is a retained-register free-energy-decrease diagnostic, not global entropy production; a full entropy-production balance would require a bath dilation and outgoing-ancilla correlations. The model also uses phenomenological Markovian relaxation and does not establish a BLP information-backflow result. Finally, the ideal shot counts in Sec.~\ref{sec:operational} omit all experimental imperfections, so the predicted gains should not be read as demonstrated experimental resolution.

\section{Conclusion}

We have studied open-loop allocation of a fixed waiting-time budget in a finite-memory collision model with a fixed compression permutation, a selected-memory partial-SWAP with a fresh ancilla, a subsequent reset-SWAP, and finite-temperature relaxation of the target and retained memories. The contribution is a narrow, architecture-specific comparison of waiting-time policies, not a new form of memory-assisted cooling or a new optimal-control principle. The baseline mechanism is a combined relaxation-induced reshaping of the retained state: the depleted $M_2$ marginal moves toward the bath polarization and its correlations with the reset register are attenuated, producing a favorable population imbalance for the next compression while the target is still at its bath polarization. The calculations do not separate the marginal and correlation changes as independent causal contributions; this benefit later competes with target thermalization as cooling proceeds.

At the finite-collision baseline $y=0.4$, the optimized five-cycle schedule is
\[
\boldsymbol{\tau}^{*}=(3.137220,\,0.724342,\,0.138438,\,0).
\]
It raises the target polarization from $0.901741$ under uniform waiting to $0.908467$. A simpler two-slot front-loaded policy reaches $0.908452$, capturing $99.77\%$ of the full timing gain. Equalizing the memory relaxation rates leaves a comparable gain, so rate asymmetry is not required for front-loaded timing. Joint optimization of $y$ and waiting times for the baseline sequence selects $y=0$ with polarization $0.934762$, an ideal replacement limit rather than a finite partial-SWAP collision.

The cycle saving depends on the requested polarization threshold: the one-cycle reduction at $0.905$ applies only in the interval $0.901741<\eps_T^*\leq0.908467$, while other thresholds give different savings. At longer horizons, the reported refined values are the best among the five highest-ranked uniform-wait candidates, not global optima over all memory sequences and waiting vectors; at $N=12$ the refined value is explicitly a lower bound because sequences outside the top five were not refined. The PPA and unrestricted spectral comparators attain higher polarizations under stronger reset or compression controls. The reported timing differences are modest and require about $2\times10^5$ ideal shots per protocol for a five-standard-deviation baseline comparison; realistic preparation, gate, readout, calibration, and drift errors would likely obscure the gain unless they are substantially smaller than this ideal statistical scale. The reset-register bit-flip and depolarizing tests retain a positive timing gain up to $p=0.1$ when one reset-register error channel is applied per nonterminal inter-cycle step. This parameter is not a per-gate error rate, and the tests do not include noisy compression, partial-SWAP, reset-SWAP, state-preparation, or measurement operations; they should not be read as a general hardware-robustness result. For target polarization alone, the particular cycle maps also admit an exact population-vector representation, although the full density matrix is retained for the correlation diagnostics. No asymptotic HBAC improvement, superiority over PPA, or thermodynamic-efficiency advantage is established.

\section*{Statements and Declarations}

\noindent\textbf{Funding.} No funding was received for conducting this study or preparing this manuscript.

\noindent\textbf{Competing interests.} The author declares no competing interests.

\noindent\textbf{Author contributions.}     Amin Mohammadi: Conceptualization, methodology, theoretical analysis, numerical simulations, data analysis, visualization, and writing—original draft preparation and review and editing.

\noindent\textbf{Data availability.} The numerical data generated and analyzed during this study, together with the Python scripts required to reproduce the reported simulations and figures, are provided accompanying this article.

\noindent\textbf{Use of generative AI.} During manuscript preparation, ChatGPT (OpenAI) was used to assist with literature discovery and synthesis, revision of portions of the original draft, and development and debugging of computational scripts. The author reviewed the AI-assisted material and takes full responsibility for the final work.

\appendix
\section{Adjoint sensitivity calculation}
\label{app:adjoint}

For a perturbation $\delta\tau_k$ of the $k$th waiting interval, the state variation immediately after that interval is
\begin{equation}
\delta\rho_k=\delta\tau_k\,\mathcal L(\rho_k)+O(\delta\tau_k^2),
\end{equation}
where $\rho_k=\mathcal G_{\tau_k}(\bar\rho_k)$. Subsequent evolution is linear and CPTP. Propagating the terminal observable $Z_T$ backward through the adjoint maps gives $O_k$ defined by Eqs.~\eqref{eq:Oterminal} and \eqref{eq:Orecursion}. Therefore,
\begin{align}
\delta J&=\Tr[O_k\delta\rho_k]+O(\delta\tau_k^2)\\
&=\delta\tau_k\Tr[O_k\mathcal L(\rho_k)]+O(\delta\tau_k^2),
\end{align}
which yields Eq.~\eqref{eq:gradient}. This is the standard Fr\'echet derivative of the Lindblad semigroup combined with dual Heisenberg propagation.

\small
\setlength{\bibsep}{2pt}

\end{document}